\documentclass[11pt, a4paper]{article}%
\usepackage{mathtools}
\usepackage{xcolor}
\usepackage[colorlinks=true, linkcolor=blue]{hyperref}
\hypersetup{
    colorlinks=true,
    linkcolor=blue,
    citecolor=blue,
    urlcolor=blue
}
\mathtoolsset{showonlyrefs=true}
\usepackage{amsfonts}
\IfFileExists{dsfont.sty}{\usepackage{dsfont}}{}
\usepackage{amssymb,bm}
\usepackage{graphicx}
\usepackage{pgfplots}
\pgfplotsset{compat=1.18}
\usepackage[font=footnotesize]{caption}
\usepackage{subcaption}
\usepackage{natbib}
\usepackage{tikz}
\usetikzlibrary{arrows.meta}
\usepackage{cancel}

\numberwithin{equation}{section}
\numberwithin{figure}{section}
\numberwithin{table}{section}
\providecommand{\U}[1]{\protect\rule{.1in}{.1in}}
\newtheorem{theorem}{Theorem}[section]

\newtheorem{definition}{Definition}[section]

\newtheorem{lemma}[theorem]{Lemma}
\newtheorem{proposition}[theorem]{Proposition}

\newtheorem{remark}{Remark}[section]
\newenvironment{proof}[1][\textit{Proof}]
  {\par\medskip\noindent\textbf{#1.} }
  {\hfill \rule{0.5em}{0.5em}\par\medskip}
\IfFileExists{dsfont.sty}{\newcommand{\ind}{\mathds{1}}}{\newcommand{\ind}{\mathbf{1}}}

\newcommand{\E}{\mathbb{E}}
\renewcommand{\P}{\mathbb{P}}
\newcommand{\R}{\mathbb{R}}
\newcommand{\C}{\mathbb{C}}

\newcommand{\cC}{\mathcal{C}} 
\newcommand{\cD}{\mathcal{D}} 
\newcommand{\cE}{\mathcal{E}} 
\newcommand{\cL}{\mathcal{L}} 

\renewcommand{\u}[1]{\overline{#1}}
\renewcommand{\l}[1]{\underline{#1}}
\newcommand{\uc}{\u{c}}
\newcommand{\lc}{\l{c}}

\newcommand{\lr}{\l{r}}
\newcommand{\clL}{\l{\mathcal{L}}} 

\newcommand{\mF}{\bm F}
\newcommand{\mI}{\bm I}
\newcommand{\mM}{\bm M}
\newcommand{\mQ}{\bm Q}
\newcommand{\mR}{\bm R}
\newcommand{\mS}{\bm \Sigma}
\DeclareMathOperator{\diag}{diag}
\newcommand{\NOTcolor}{\color{gray}}

\newenvironment{not.env}{\NOTcolor}{}

\newcommand{\BERcolor}{\color{blue}}

\newenvironment{ber}{\BERcolor}{}
\newcommand{\bBER}{
\begin{ber}}
  \newcommand{\eBER}{
\end{ber}}

\newcommand{\NORAcolor}{\color{violeta}}

\newenvironment{nora}{\NORAcolor}{}
\newcommand{\bNORA}{
\begin{nora}}
  \newcommand{\eNORA}{
\end{nora}}

\newcommand{\HANScolor}{\color{magenta}}

\newenvironment{hans}{\HANScolor}{}
\newcommand{\bHANS}{
\begin{hans}}
\newcommand{\eHANS}{
\end{hans}}

\definecolor{violeta}{RGB}{110,45,145}

\begin{document}

\title{Optimal ratcheting of dividends in a\break regime-switching Brownian risk model}

\author{Hansj\"{o}rg Albrecher\thanks{Department of Actuarial Science, Faculty of
    Business and Economics and Swiss
  Finance Institute, University of Lausanne, UNIL-Chamberonne, CH-1015 Lausanne.},
  Bernardo D'Auria\thanks{Department of Mathematics, University of Padua, Via Trieste 63, 35121 Padua, Italy.}
and Nora Muler\thanks{Departamento de Matemática y Estadística, Universidad Torcuato Di Tella. Av. Figueroa Alcorta 7350 (C1428BIJ) Ciudad de Buenos Aires, Argentina.}}

\date{\today}

\maketitle

\abstract{
We study the problem of optimal dividend payout strategies from a surplus process in a Markov-modulated Brownian risk model under the constraint that the dividend rate can never decrease. We identify the value function as the unique viscosity solution of a coupled system of Hamilton--Jacobi--Bellman equations. For finitely many admissible dividend rates, we prove that there are finitely many continuation and action bands at each rate and in each regime, and that the value functions are piecewise exponential polynomials. Furthermore, we show that the finite-grid solution converges uniformly to the value function for a continuous interval of admissible dividend rates, and we prove that the value function is continuously differentiable in the surplus variable, with a surplus derivative that depends continuously on both the surplus and the current dividend rate. The present paper extends earlier work in [H. Albrecher, P. Azcue, and N. Muler, SIAM J. Fin. Math. 13 (2022) pp. 657--701], and reveals that under Markov-modulation of the underlying surplus process the geometry of the continuation and action regions of optimal dividend strategy as well as the regularity of the value function across their boundaries can fundamentally change. In particular, in numerical examples we illustrate that continuation regions can exhibit isolated components, and that second surplus derivatives can fail to match across switching boundaries. }

\section{Introduction}
Dividend decisions of an insurance company are inherently forward-looking: capital distributed to shareholders is no longer available to absorb future
losses or to generate future dividend payments. The extent to which capital should be retained depends not only on the current financial position of
the company, but also on the prospects for its future profitability and risk exposure. An additional complication arises from the fact that, in
practice, dividend policies are often designed with a view towards maintaining or increasing the level of dividend rates over time, in order to signal financial strength of the company to the shareholders and the market. The question of how to best design such a policy is particularly challenging in an economic environment that is itself subject to change.

In this paper, we investigate the implications of a strictly non-decreasing
dividend rate for an insurance company whose surplus evolves according to
a Markov-modulated Brownian risk model. Our objective is to maximize the
expected present value of future dividend payments until the time of ruin, which is a classical criterion introduced in the seminal work 
of \cite{defin} and \cite{Ger69}. A substantial amount of literature has developed to study optimal dividend problems with this objective function under a variety of 
model specifications and constraints on admissible strategies, see e.g.\ \cite{AT}
and \cite{avanzi} for surveys, and 
\cite{Schmidli2008} and \cite{AM14} for detailed expositions of the underlying stochastic control methodology.

The restriction that dividend rates may be increased but never decreased is 
referred to as \textit{ratcheting} and represents an idealized version of
the reluctance to cut dividends, which is frequently observed in practice (see e.g.\ \cite{atw}). Its
study provides a framework in which the consequences of irreversible dividend decisions
can be studied in a systematic way, and it is of interest to see the quantitative efficiency loss of the introduction of such a restriction with respect to the optimal solution without the ratcheting commitment.
The first mathematical analysis of ratcheting dividend policies was given 
in \cite{ABB}, where the admissible strategies were restricted to those
allowing for at most one increase of the dividend rate. The general problem
without a restriction on the number of increases was subsequently
studied in \cite{AAM20} for the compound Poisson risk model and in
\cite{AAM22} for its Brownian counterpart. These investigations
revealed that, for realistic model parameters, the cost of ratcheting
can be remarkably small, despite the considerable restriction it imposes
on the company's ability to react to the evolution of its surplus. Subsequently, \cite{GX2024} employed techniques from
the theory of partial differential equations to establish further
regularity properties of the value function and the associated
free boundary in the homogeneous Brownian setting, under the
assumption that the maximal admissible dividend rate does not
exceed the drift coefficient, thereby also obtaining a
characterization of an optimal feedback strategy. For an application of ratcheting in a Brownian setup in the context of variable annuities, see \cite{feng2025optimal}. 

An implicit assumption in the above models was that the characteristics of the uncontrolled surplus dynamics remain unchanged
throughout the lifetime of the company. For an insurance company operating
over an extended period of time, however, it is natural to expect
variations in both its earnings potential and the uncertainty associated
with its business. Such variations may arise from fluctuations in the
underwriting cycle, changes in the competitive environment or more
general macroeconomic developments. In the present contribution, we
allow for this additional source of uncertainty by letting the drift and the volatility 
of the Brownian risk model be modulated by an exogenous observable Markov chain. In the analysis, we also allow the discount rate to be modulated in the same way, although our main interest is in the modulation of drift and volatility. 

In the absence of the ratcheting constraint, the optimal dividend problem under regime-switching has
received considerable attention in the actuarial and mathematical
finance literature. For a Brownian surplus process with drift and
volatility modulated by an observable Markov chain, \cite{Sotomayor2011} investigated both the classical and the
singular stochastic control formulations of the problem, corresponding
to bounded and unbounded dividend rates, respectively. \cite{Jiang2012} established the optimality of regime-dependent
barrier strategies under suitable assumptions on the drift coefficients
and also allowed for regime-dependent discount rates. The case of
restricted dividend rates was further investigated by \cite{Zhu2014},
who provided sufficient conditions for the optimality of regime-dependent
threshold strategies. Further developments in the diffusion setting
include the restriction of dividend decisions to random observation
times in \cite{WWY2012}, the extension to general
regime-switching diffusions in \cite{ZC2013}, the
incorporation of capital injections in  \cite{ZY2016},
the consideration of regime-dependent bankruptcy levels in
\cite{FSZ2022}, and diffusion models with endogenous regime switching,
where changes in the dynamics of the surplus process are triggered by
the surplus itself rather than by an external Markov chain, cf.\ \cite{WXYZ2026}.

A common feature of these contributions is that past dividend decisions do not impose a lower bound on future dividend rates, so that adjustments in either direction are possible in response to changes in the economic environment. Under a ratcheting constraint, however, an increase in the dividend rate constitutes an irreversible decision whose desirability needs to be assessed also in view of possible future regime changes. The present paper thus brings together two strands of the literature, namely dividend optimization under regime-switching and the study of ratcheting dividend policies.

In a homogeneous environment, the decision to increase the dividend rate is driven by the evolution of the surplus relative to the already committed level of dividend payments. In the presence of regime-switching, the attractiveness of an increase may change even in the absence of a change in the surplus. Moreover, a dividend rate that appears appropriate during a period of high profitability may become a considerable burden under less favourable conditions. A company may thus have an incentive to postpone an increase in dividends in anticipation of a possible deterioration of its operating environment. Conversely, the prospect of eventually entering a more favourable regime may influence dividend decisions under currently adverse conditions. It is precisely this interplay between the reversibility of regime changes and the irreversibility of dividend rate increases that is at the heart of the problem studied in this paper.

From a mathematical point of view, the ratcheting constraint necessitates
the inclusion of the current dividend rate as a state variable, in
addition to the current surplus. The Markovian environment introduces
a further, discrete state variable, so that the problem amounts to a
family of two-dimensional stochastic control problems linked through
the transition rates of the underlying Markov chain. The associated
Hamilton--Jacobi--Bellman formulation consequently takes the form of
a system of coupled variational inequalities, rather than a single
variational inequality as in the homogeneous Brownian setting.

What makes this coupling particularly interesting is that it operates not only
through the value functions associated with the individual regimes,
but also, indirectly, through the structure of the optimal strategies
in these regimes. Indeed, the incentive to increase the dividend rate
in a particular regime depends on the opportunities for, and the
consequences of, subsequent dividend rate increases in the other regimes.
The respective regions of the state space in which an increase of the
dividend rate is desirable therefore cannot be determined independently
of one another. This raises the question of which of the structural
properties established for the homogeneous Brownian risk model in
\cite{AAM22} carry over to the Markov-modulated setting,
and to what extent new techniques are needed to accommodate
the interaction between regimes. We carry out the corresponding analysis in the present paper and, as will be illustrated in the numerical section, some rather unexpected patterns may emerge, including band structures and isolated regions of inaction in the state space surrounded by regions in which the dividend rate is immediately increased. This contrasts with the considerably simpler structure of optimal dividend strategies established for the non-ratcheting problem, where, under suitable assumptions, regime-dependent barrier or threshold strategies are optimal (see \cite{Sotomayor2011,Jiang2012,Zhu2014}).

The irreversibility of dividend rate increases also connects our
problem to studies of ratcheting consumption in the mathematical finance
literature, including \cite{dybvig}, \cite{elie},
\cite{Jeon18} and \cite{bayr}. In contrast
to the typical lifetime consumption problem, however, the criterion
considered here is linear in the dividend rate, and the horizon over
which payments can be made is itself affected by the chosen strategy
through the time of ruin. These features, together with the possibility
of regime changes, give rise to a different mathematical structure.


The rest of the paper is organized as follows. Section \ref{Model and basic results} defines the model and establishes some basic properties of the value function. 
Section \ref{sec:constant-dividend-rate} studies the case of a constant dividend rate, which serves as a benchmark and boundary condition subsequently. 
Section \ref{Hamilton-Jacobi-Bellman equations} characterizes the value function as the unique solution of a coupled system of Hamilton-Jacobi-Bellmann equations with given boundary conditions. 
The case of a finite grid of admissible dividend rates is studied in Section \ref{sec:fin}, and in Section \ref{sec:N.regimes.finite.bands} it is shown that for each current rate and regime, there are at most finitely many switching levels between dividend rate increases and non-increases across the surplus values. 
In Section~\ref{subsec:continuous.rate.approximation}, we prove uniform convergence of the finite-grid value functions to the continuous-rate value function and show that the latter is continuously differentiable in the surplus variable, with a surplus derivative that depends continuously on both the surplus and the current dividend rate. 
Section \ref{sec:numerical examples} then provides numerical illustrations, and Section \ref{sec:conclusions} concludes and gives some directions for future research. Some of the more technical proofs are delegated to an appendix. 

\section{Model and basic results \label{Model and basic results}}

Let $(\Omega,\mathcal{F},\left(\mathcal{F}_{t}\right)_{t\geq0},\mathcal{P})$ be a complete probability space with $\left(\mathcal{F}_{t}\right)_{t\geq0}$ the completed filtration generated by a standard Brownian motion $W:=(W_t, t\ge0)$ and a continuous-time Markov chain $Z:=(Z_t, t\ge0)$, referred to as the \emph{regime}, with finite state space $E=\{1, \ldots, N\}$ and irreducible generator matrix $\mQ=(q_{ij})_{i,j\in E}$. We call $q(z)=-q_{zz}$ for any $z\in E$ and we assume that $W$ and $Z$ are independent.

On this state space we define the surplus process of a company as a regime-switching Brownian motion (rsBM) given by the strong solution of the following SDE
$$
dX_t = \mu(Z_t) dt+\sigma(Z_t) dW_{t},
$$
with $(X_0,Z_0)$ measurable with respect to $\mathcal{F}_0$ and $\mu:E\to\R$, $\sigma:E\to(0,\infty)$ two functions defining the regime-dependent drift and volatility of the surplus process. We define $\mM=\diag\{\mu(z), z\in E\}$ and $\mS=\diag\{\sigma(z), z\in E\}$.
We also denote by $\left(\mathcal{G}_{t}\right)_{t\geq0}$ the natural filtration generated by the process $(X_t, t\geq0)$. Of course, $\mathcal{G}_{t}\subseteq\mathcal{F}_{t}$ for all~$t\geq0$, while $\left(\mathcal{F}_{t}\right)_{t\geq0}$ coincides with the completed filtration generated by the Markov-modulated Brownian motion~$(X,Z)$.

The company uses part of the surplus to pay dividends to the shareholders with rates in a closed set $S\subseteq\lbrack0,\uc]$, where $0\leq\uc \in S$ is the maximum dividend rate possible.
Let us denote by~$C_{t}$ the rate at which the company pays dividends at time $t$.
Given an initial surplus $X_{0}=x$, an initial state of the regime $Z_0=z$ and a minimum dividend rate $c\in S$ at $t=0$, a dividend ratcheting strategy is given by $C=\left(C_{t}, t\geq0\right)$, and it is \emph{admissible} if it is non-decreasing, right-continuous, $\mathcal{F}$-adapted, and it satisfies $C_{t}\in S$ for all~$t\ge0$ and {$C_0\geq c$ (an immediate increase is allowed)}.
The controlled surplus process can be written as%
\begin{equation}
X_{t}^{C}=X_{t}-\int_{0}^{t}C_{s}ds. \label{XtC}%
\end{equation}

Define $\Pi_c^S$ as the set of admissible dividend ratcheting strategies with minimum initial dividend rate $c\in S$. 
Given $C\in\Pi_c^S$, the expected discounted dividends until ruin, starting from state $(x,z)$, are given by
$$
J(x,z;C)=\E_{x,z}\left[\int_0^\tau e^{-R_s}C_s\,ds\right],
$$
where $\tau=\inf\{t\geq0:X_t^C=0\}$ is the ruin time and $R_t=\int_0^t r(Z_s)\,ds$ is the cumulative discount process, with $r:E\to(0,\infty)$ the (possibly) regime-dependent discount rate.
Set $\mR=\diag\{r(z), z\in E\}$. For $i\in E$, we also write $\mu_i=\mu(i)$, $\sigma_i=\sigma(i)$, $r_i=r(i)$ and $q_i=q(i)$.

Hence, for any initial surplus $x\geq0$, regime state $z$ and dividend rate $c$, our aim is to maximize%
\begin{equation}
V^S(x,z,c)=\sup_{C\in{\Pi_c^S}} J(x,z;C). \label{Optimal Value Function}%
\end{equation}

We denote the state space of the control problem by $\cE=[0,\infty)\times E\times S$ and its restriction to regime $i$ by $\cE_i=[0,\infty)\times\{i\}\times S$.


\begin{remark}
\normalfont
\label{Optima sin ratcheting} The dividend optimization problem without the ratcheting constraint, i.e., where the dividend strategy $C=\left(C_{t}\right)_{t\geq0}$ is not necessarily non-decreasing, has been studied in the literature. \citet{Sotomayor2011,Jiang2012} studied the problem in which the set of admissible dividend rates, $S$, is unbounded. \citet{Sotomayor2011} also considered the problem with bounded admissible dividend rates, focusing on the case in which the environment admits two possible regime states.
The ratcheting optimization problem can be modeled in a three-dimensional setting, the non-ratcheting modulated problem is two-dimensional.
If $V_{NR}(x,z)$ denotes its optimal value function, then clearly $V^{S}(x,z,c)\leq V_{NR}(x,z)$ for all $x\geq0$, $z \in E$ and $c\in S$.
In \citet{Sotomayor2011}, it has been shown that, in general, the function $V_{NR}$ is twice continuously differentiable in $x$, except for a finite set of points, and it is continuously differentiable everywhere. \hfill $\diamond$
\end{remark}

\bigskip

We now state a straightforward result regarding the boundedness and
monotonicity of $V^S$.

\begin{proposition}\label{Monotone Optimal Value Function}
The optimal value function $V^{S}(x,z,c)$ is bounded by $\uc/\lr$, non-decreasing in~$x$ and non-increasing in $c$. Here, $\lr:=\min_{z\in E} r(z)>0$.
\end{proposition}
\begin{proof}
Having that $C_t\leq \uc$ for all $t\ge0$ and any admissible strategy $C$,
it follows immediately that $V^S(x,z,c)\leq \uc/\lr$ for all $x\geq0$, $c\in S$ and $z \in E$.\\
For $c_1\leq c_2$, we have $\Pi_{c_2}^S\subseteq\Pi_{c_1}^S$, which gives monotonicity in $c$.

To prove monotonicity in $x$, fix $0\leq x_1\leq x_2$, $z\in E$ and $C\in\Pi_c^S$.
Under the same driving noises and the same strategy $C$, the two controlled surplus processes satisfy $X_t^{x_2,C}-X_t^{x_1,C}=x_2-x_1$.
Their ruin times therefore satisfy $\tau_1\leq\tau_2$, and, since dividend rates are nonnegative, $J(x_1,z;C)\leq J(x_2,z;C)$.
Taking the supremum over $C\in\Pi_c^S$ gives the desired monotonicity.
\end{proof}

Let us state the following lemma regarding the asymptotic value of the optimal value function. The proof is given in Appendix~\ref{app:basic.results}.
\begin{lemma}\label{lem:lim.v.c}
The following limit holds for all $c\in S$ and $z\in E$:
\begin{equation}\label{eq:lim.v.c}
\lim_{x\rightarrow\infty} V^{\left\{c\right\}}(x,z,c)=c \, \rho(z)
\end{equation}
where $\vec \rho= (\mR-\mQ)^{-1} \vec 1$ and $\rho(z)$ is its $z$-th component.
\end{lemma}

For a scalar function $f:\cE\to\R$, we write $f_i(x,c)=f(x,i,c)$ and $\vec f(x,c)=(f_i(x,c))_{i\in E}$.
Throughout the paper, vector inequalities and maxima are understood component-wise.

\begin{proposition}[Boundary values and limit at infinity]
\label{prop:optimized.boundary.values}
Let $S\subseteq[0,\uc]$ be an admissible set of dividend rates
containing $\uc$. For every $z\in E$, $c\in S$ and $x\geq0$,
\begin{equation}\label{eq:optimized.boundary.values}
V^S(0,z,c)=0,\qquad
V^S(x,z,\uc)=V^{\{\uc\}}(x,z,\uc),
\end{equation}
and
\begin{equation}\label{eq:optimized.value.bounds}
V^{\{\uc\}}(x,z,\uc)\leq V^S(x,z,c)\leq\uc\rho(z).
\end{equation}
In particular, 
\begin{equation}\label{boundary.infinity.optimized}
\lim_{x\to\infty}\vec V^S(x,c)=\uc\vec\rho.
\end{equation}
\end{proposition}

\begin{proof}
On the one hand, the value at $x=0$ is zero because ruin occurs immediately. On the other hand, when starting at the maximum rate $\uc$,
no further increase is admissible, so the only strategy is to
pay $\uc$ until ruin, establishing ~\eqref{eq:optimized.boundary.values}.

Consider any initial rate $c\in S$, then an immediate increase to $\uc$
is admissible and gives the lower bound in
\eqref{eq:optimized.value.bounds}. Since every admissible strategy
pays at most $\uc$, its payoff is bounded above by
\[
\uc\,\E_z\left[\int_0^\infty e^{-R_t}\,dt\right]
=\uc\rho(z),
\]
where the equality follows from the representation established
in the proof of Lemma~\ref{lem:lim.v.c}.
Applying that lemma to the fixed rate $\uc$, we obtain
\[
0\leq\uc\rho(z)-V^S(x,z,c)
\leq\uc\rho(z)-V^{\{\uc\}}(x,z,\uc)\longrightarrow0.
\]
The right-hand side is independent of $c$, which also proves
uniform convergence. Since $E$ is finite, the convergence is
uniform over regimes as well.
\end{proof}

\begin{remark}
If the discount rate is independent of the state, i.e., $r(z)=r$ for all $z\in E$, then $\mR=r\mI$ and $\mQ\vec 1=\vec 0$, so we have $(\mR-\mQ)\vec 1=r\vec 1$.
Since $\vec\rho=(\mR-\mQ)^{-1}\vec 1=(1/r) \vec 1$,
we then obtain
\begin{equation}\label{eq:lim.v.c.rateConstant}
\lim_{x\rightarrow\infty} V^{\left\{c\right\}}(x,z,c)=c/r,
\qquad c\in S.
\end{equation}
\end{remark}

We next establish the global Lipschitz
continuity of the optimal value function.

\begin{proposition}
\label{prop.glob.lipschitz}There exists a constant $L>0$ such
that
$$
0\leq V^{S}(x_{2},z,c_{1})-V^{S}(x_{1},z,c_{2})\leq L\left[  \left(  x_{2}
-x_{1}\right)  +\left(  c_{2}-c_{1}\right)  \right]
$$
for all $z\in E$, $0\leq x_{1}\leq x_{2}$ and $c_{1},c_{2}\in S$ with $c_{1}\leq c_{2}.$
\end{proposition}

The proof is given in Appendix~\ref{app:basic.results}.\\

The following lemma states the dynamic programming principle, its proof is similar to the one of Lemma 1.2 in  \cite{AM14}.

\begin{lemma}\label{DPP} 
Given any stopping time $\widetilde{\tau}$, we can write
$$
V^{S}(x,z,c)
=
\sup_{C\in\Pi_c^S}
\E_{x,z}\left[
\int_{0}^{\tau\wedge\widetilde{\tau}}
e^{-R_s}C_s\,ds
+
e^{-R_{\tau\wedge\widetilde{\tau}}}
V^{S}\left(
X_{\tau\wedge\widetilde{\tau}}^{C},
Z_{\tau\wedge\widetilde{\tau}},
C_{\tau\wedge\widetilde{\tau}}
\right)
\right].
$$
Here $\tau$ denotes the ruin time corresponding to $C$.
On~$\{\tau\wedge\widetilde\tau=\infty\}$, the terminal term is defined as zero.
\end{lemma}

\section{Constant dividend rate}
\label{sec:constant-dividend-rate}

First, consider the case $S=\left\{  c\right\}  $.
In this case, the unique admissible strategy consists of paying a constant dividend rate $c$ up to the ruin time.
The generator of the controlled modulated surplus process $(X_{t}^{\{c\}},Z_t)$, acting on a twice continuously differentiable function with values in~$\R^{|E|}$, $\vec f(x)=(f(x,z))_{z\in E}$, is given by
\begin{equation}\label{Lc}
\cL^{\{c\}} \vec f(x)=\tfrac{1}{2} \mS^2 \vec f''(x) + (\mM-c \mI) \vec f'(x) + \mQ \vec f(x).
\end{equation}
For functions depending also on the dividend rate, we use the shorthand $\cL(\vec f)(x,c):=\cL^{\{c\}}\vec f(\cdot,c)(x)$.

Correspondingly, the value function $\vec V^c(x)=(V^{\left\{c\right\}}(x,z,c))_{z\in E}$,
is the unique solution of the second-order differential equation%
\begin{equation}\label{Vc.ODE.gen}
\cL^{\{c\}} \vec V^c(x)- \mR \, \vec V^c(x) + c \, \vec 1 = \vec 0
\end{equation}
with boundary conditions $\vec V^c(0) = \vec 0$ and
$\lim_{x\rightarrow\infty} \vec V^c(x)= c \, \vec \rho$ where $\vec \rho= (\mR-\mQ)^{-1} \vec 1$ as in Lemma~\ref{lem:lim.v.c}.

Making the generator ~\eqref{Lc} explicit in~\eqref{Vc.ODE.gen}, we get that the value function $\vec V^c$ is the unique solution of the system of second-order differential equations%
\begin{equation}\label{Vc.ODE}
\tfrac{1}{2} \mS^2 (\vec V^c)''(x) + (\mM-c \mI) (\vec V^c)'(x) + (\mQ - \mR) \vec V^c(x) = - c \, \vec 1 \ .
\end{equation}

The solution of~\eqref{Vc.ODE} is given by the sum of a particular solution of the non-homogeneous equation and a linear combination of the $2N$ linearly independent solutions of the homogeneous equation.
We look for a constant particular solution $\vec V^c_p$ that should satisfy
\begin{equation*}\label{Vc.ODE.part}
(\mQ - \mR) \vec V^c_p = - c \, \vec 1,
\end{equation*}
and thus $\vec V^c_p = c \, (\mR-\mQ)^{-1} \vec 1 = c \, \vec \rho$.

The homogeneous equation associated to~\eqref{Vc.ODE} is given by
\begin{equation}\label{Vc.ODE.hom}
\tfrac{1}{2} \mS^2 (\vec V^c_h)''(x) + (\mM-c \mI) (\vec V^c_h)'(x) + (\mQ - \mR) \vec V^c_h(x) = \vec 0.
\end{equation}
For the first-passage analysis, fix $C_t\equiv c$ and $X_0^C=0$.
Define $\tau_0=0$ and, for $x>0$, $\tau_x=\inf\{t\ge0:X_t^C\ge x\}$, while for $x<0$, $\tau_x=\inf\{t\ge0:X_t^C\le x\}$.
The regime-dependent discounting is incorporated through
\begin{equation}
\E_{0,i}[e^{-R_t+\theta X_t^C}; Z_t=j]
= (e^{\mF(\theta)t})_{ij},
\end{equation}
where the killed matrix exponent $\mF(\theta)$ is obtained by applying $\cL^{\{c\}}-\mR$ to exponential test functions.
Specifically, for $f_{\theta,v}(x)=e^{\theta x}v$, with $\theta\in\C$ and $v\in\C^N$,
$$
\cL^{\{c\}}f_{\theta,v}(x)-\mR f_{\theta,v}(x)
= e^{\theta x}\mF(\theta)v,
$$
and hence
\begin{equation}\label{F}
\mF(\theta)
= \tfrac{1}{2}\mS^2\theta^2
+ (\mM-c\mI)\theta
+ (\mQ-\mR).
\end{equation}

On $\{\tau_x<\infty\}$, the strong Markov property implies that the conditional law of the process $(X^C_{t+\tau_x}-X^C_{\tau_x},Z_{t+\tau_x})$, $t\ge0$, given $\mathcal{F}_{\tau_x}$, is the law of $(X^C_t,Z_t)$, $t\ge0$, under $\P_{0,Z_{\tau_x}}$.
Consequently, when parameterized by the distance $|x|$, the phase processes at upward and downward passage are time-homogeneous Markov chains.
Killing at rate $r(Z_t)$ is represented by adjoining an absorbing state $\dagger$.

Let $\Lambda^\pm$ be the corresponding $N\times N$ subgenerator matrices on $E$, so that
\begin{equation}\label{Lambda.pm}
\E_{0,i}[e^{-R_{\tau_x}}; \tau_x<\infty, Z_{\tau_x}=j]
= (e^{\Lambda^\pm |x|})_{ij},
\qquad \pm x\ge0,\quad i,j\in E.
\end{equation}
Thus $\Lambda^\pm$ corresponds to upward passage for $\pm X^C$.

The time change $u=R_t$ turns discounting into killing at unit rate and replaces the killed matrix exponent $\mF(\theta)$ by $\mR^{-1}\mF(\theta)$, without changing its determinant zeros.
By \citet[Theorem~1]{DAuria2010}, applied to the time-changed process and its negative, the zeros of $\det\mF(\theta)$ with positive real part are the eigenvalues of $-\Lambda^+$, whereas those with negative real part are the eigenvalues of $\Lambda^-$, counting algebraic multiplicities.
There are $N$ zeros in each open half-plane.
Both $\Lambda^+$ and $\Lambda^-$ therefore have eigenvalues with strictly negative real parts, and $e^{\Lambda^\pm a}\to0$ as~$a\to\infty$.

Finally, splitting the total discounted dividends at the ruin time $\tau$ and using the strong Markov property, we obtain
\begin{align}
V^{\{c\}}(x,i,c)
&=c\rho(i)-c\,\E_{x,i}\left[e^{-R_\tau}\rho(Z_\tau);\tau<\infty\right] \nonumber\\
&=c\rho(i)-c\,\E_{0,i}\left[e^{-R_{\tau_{-x}}}\rho(Z_{\tau_{-x}});\tau_{-x}<\infty\right] \nonumber\\
&=c\left[\left(\mI-e^{\Lambda^-x}\right)\vec\rho\right]_i,
\label{eq:fixed.rate.representation}
\end{align}
where the last two equalities follow from spatial homogeneity of the surplus process and~\eqref{Lambda.pm}, respectively.

\section{Hamilton-Jacobi-Bellman equations
\label{Hamilton-Jacobi-Bellman equations}}

We now address the control problem in which the dividend rate might increase and formulate the corresponding Hamilton--Jacobi--Bellman (HJB) system. We consider the case that the set of dividend rates is an interval as well as the case that the set of dividend rates is finite. The constant-rate problem of Section~\ref{sec:constant-dividend-rate} supplies the boundary value at the maximum rate $\uc$.

\subsection{Dividend rates in an interval}

We first consider the case $S=[\lc,\uc]$, with $0\leq\lc<\uc$.
By Proposition~\ref{Monotone Optimal Value Function}, the value function is non-increasing in $c$.
Assuming sufficient regularity, we expect the value function to satisfy the following HJB system for the unknown $\vec U$, in which the ratcheting constraint is expressed by~$\partial_c\vec U\leq\vec 0$:
\begin{subequations}\label{HJB.S.continuous}
\begin{align}
\max\Bigl\{
\cL\bigl(\vec U\bigr)(x,c)-\mR\,\vec U(x,c)+c\vec 1,\;
\partial_c\vec U(x,c)
\Bigr\}&=\vec 0,
&&x>0,\quad c\in[\lc,\uc), \label{HJB.S.continuous.interior}\\
\cL\bigl(\vec U\bigr)(x,\uc)-\mR\,\vec U(x,\uc)+\uc\vec 1
&=\vec 0,
&&x>0. \label{HJB.S.continuous.top}
\end{align}
\end{subequations}
The equation on the upper boundary $c=\uc$ is written separately because no
further increase of the dividend rate is admissible there. 

For every regime $i\in E$, Equation~\eqref{HJB.S.continuous.interior} reads
\begin{equation}\label{HJB.S.continuous.componentwise}
\begin{split}
\max\Bigl\{&
\frac{\sigma_i^2}{2}\,\partial_{xx}U_i(x,c)
+(\mu_i-c)\,\partial_xU_i(x,c)
-(r_i+q_i)U_i(x,c)
\\
&+\sum_{j\ne i}q_{ij}U_j(x,c)
+c,\;
\partial_cU_i(x,c)
\Bigr\}=0.
\end{split}
\end{equation}
Thus, a change from Regime $i$ to Regime $j$ is incorporated through the term
$q_{ij}U_j(x,c)$. If the point $(x,j,c)$ belongs to the action region of the
new regime, the value $U_j(x,c)$ already includes the optimal immediate
increase of the dividend rate after the regime switch.

To describe the continuation and action regions in the classical
setting, suppose temporarily that $\vec U$ is a sufficiently smooth
solution of~\eqref{HJB.S.continuous.interior}.
For each regime $i\in E$, define these regions, respectively, by,
\begin{align}
\cC_i&:=\{(x,i,c)\in\cE_i:x>0,\ c\in[\lc,\uc),\
\partial_cU_i(x,c)<0\},\label{def.continuous.continuation}\\
\cD_i&:=\{(x,i,c)\in\cE_i:x>0,\ c\in[\lc,\uc),\
\partial_cU_i(x,c)=0\}.\label{def.continuous.action}
\end{align}
Since $\partial_cU_i\leq0$, these sets partition the state space in Regime $i$. The HJB system gives
\begin{align}
\bigl[\cL(\vec U)(x,c)-\mR\vec U(x,c)+c\vec1\bigr]_i&=0,
&& (x,i,c)\in\cC_i,\label{HJB.S.continuous.C}\\
\bigl[\cL(\vec U)(x,c)-\mR\vec U(x,c)+c\vec1\bigr]_i&\leq0,
&& (x,i,c)\in\cD_i.\label{HJB.S.continuous.D}
\end{align}
The boundary $c=\uc$ is governed separately by
\eqref{HJB.S.continuous.top}. Since the value function might not be smooth
across the free boundaries, the HJB system will be interpreted in the
viscosity sense below; the classical region description above applies
where the indicated derivatives exist.

By Proposition~\ref{prop:optimized.boundary.values}, the boundary
conditions associated with~\eqref{HJB.S.continuous} are
\begin{equation}\label{HJB.S.continuous.boundary}
\vec U(0,c)=\vec 0,\qquad
\vec U(x,\uc)=\vec V^{\uc}(x),\qquad
\lim_{x\to\infty}\vec U(x,c)=\uc\,\vec\rho,
\quad c\in[\lc,\uc],
\end{equation}
where $\vec V^{\uc}$ is the value function corresponding to the dividend rate $\uc$ and
$\vec\rho=(\mR-\mQ)^{-1}\vec 1$.

We now give the viscosity formulation for the coupled system generated by the Markov chain. A scalar function $f:[0,\infty)\times[\lc,\uc]\to\R$ is called \emph{$(2,1)$-differentiable} if $f$, $f_x$, $f_{xx}$, and~$f_c$ are continuous on the neighborhood under consideration; at a rate endpoint the derivatives are understood through a smooth local extension. 
For a vector function $\vec u=(u_i)_{i\in E}$ and\break a~$(2,1)$-differentiable function $f$, define
\begin{equation}\label{Hamiltonian.continuous.Markov}
\begin{split}
\mathcal H_i[\vec u,f](x,c)
:=\max\bigg\{&
\frac{\sigma_i^2}{2}\,\partial_{xx}f(x,c)
+(\mu_i-c)\,\partial_xf(x,c)
+\sum_{j\in E}q_{ij}u_j(x,c)\\
&-r_i u_i(x,c)+c,\;
\partial_cf(x,c)
\bigg\}.
\end{split}
\end{equation}
Only the derivatives are taken from the scalar test function $f$.
All zero-order terms are evaluated using the solution vector $\vec u$,
including its $i$-th component. 

\begin{definition}\label{def.viscosity.continuous.Markov}
Let $\vec u=(u_i)_{i\in E}$ be locally Lipschitz on
$[0,\infty)\times[\lc,\uc]$.
\begin{enumerate}
\item The function $\vec u$ is a viscosity supersolution of
\eqref{HJB.S.continuous.interior} at $(x,c)\in
(0,\infty)\times[\lc,\uc)$ if, for every $i\in E$ and every
$(2,1)$-differentiable function $\phi$ such that
$u_i-\phi$ has a local minimum equal to zero at $(x,c)$,
\[
\mathcal H_i[\vec u,\phi](x,c)\leq0.
\]
\item The function $\vec u$ is a viscosity subsolution of
\eqref{HJB.S.continuous.interior} at $(x,c)\in
(0,\infty)\times[\lc,\uc)$ if, for every $i\in E$ and every
$(2,1)$-differentiable function $\psi$ such that
$u_i-\psi$ has a local maximum equal to zero at $(x,c)$,
\[
\mathcal H_i[\vec u,\psi](x,c)\geq0.
\]
\item It is a viscosity solution if it is both a viscosity supersolution and a
viscosity subsolution in every component.
\end{enumerate}
At $c=\lc$, local extrema are taken relative to
$(0,\infty)\times[\lc,\uc]$; no prescribed value is imposed on this edge.
The condition at $c=\uc$ is imposed separately through
\eqref{HJB.S.continuous.top}, or equivalently through the boundary value
$\vec u(x,\uc)=\vec V^{\uc}(x)$.
\end{definition}

The inequality convention in
Definition~\ref{def.viscosity.continuous.Markov} agrees with that in
\citet{AAM22}. Here, regime switching introduces an additional coupling through
the values $u_j(x,c)$, $j\ne i$.

\begin{proposition}\label{prop.value.viscosity.continuous.Markov}
For $S=[\lc,\uc]$, the value function
\[
\vec V(x,c):=\bigl(V^S(x,i,c)\bigr)_{i\in E}
\]
is a viscosity solution of~\eqref{HJB.S.continuous.interior} on
$(0,\infty)\times[\lc,\uc)$. It also satisfies
\eqref{HJB.S.continuous.top} and the boundary conditions
\eqref{HJB.S.continuous.boundary}.
\end{proposition}

The proof is given in Appendix~\ref{app:viscosity.Markov}.\\
\noindent We now give the comparison result for the coupled system.
\begin{lemma}\label{lem.comparison.continuous.Markov}
Let $\vec v$ be a viscosity subsolution and $\vec w$ a viscosity
supersolution of~\eqref{HJB.S.continuous.interior}. Assume that both functions
are locally Lipschitz, and that
\[
\vec v(0,c)\leq\vec w(0,c),\qquad
\vec v(x,\uc)\leq\vec w(x,\uc).
\]
Assume also, uniformly in $c\in[\lc,\uc]$, that
\[
\limsup_{x\to\infty}\vec v(x,c)
\leq\uc\vec\rho
\leq
\liminf_{x\to\infty}\vec w(x,c).
\]
Then
\[
\vec v(x,c)\leq\vec w(x,c),
\qquad \text{for all }(x,c)\in[0,\infty)\times[\lc,\uc].
\]
\end{lemma}

The proof is given in Appendix~\ref{app:viscosity.Markov}.
\begin{theorem}\label{thm.characterization.continuous.Markov}
The value function $\vec V$ is the unique locally Lipschitz
viscosity solution $\vec u$ of
\eqref{HJB.S.continuous.interior}
and satisfies
\[
\vec u(0,c)=\vec0,\qquad
\vec u(x,\uc)=\vec V^{\uc}(x),\qquad
\lim_{x\to\infty}\vec u(x,c)=\uc\vec\rho,
\]
where the convergence is uniform in $c\in[\lc,\uc]$.
\end{theorem}

\begin{proof}
Existence and the boundary conditions, including the uniform
limit at infinity, follow from
Propositions~\ref{prop.value.viscosity.continuous.Markov}
and~\ref{prop:optimized.boundary.values}.
Uniqueness follows by applying
Lemma~\ref{lem.comparison.continuous.Markov}
in both directions.\end{proof}

\section{Finite dividend rates}\label{sec:fin}
Let $S=\{c_k\}_{k=1,\ldots,K}$ with $\lc=c_1<\cdots<c_K=\uc$, and write $\vec V^{\,k}(x)=\bigl(V^S(x,i,c_k)\bigr)_{i\in E}$.
At the maximum rate $c_K$, no further increase is possible, so $\vec V^{\,K}$ is the fixed-rate value characterized in Section~\ref{sec:constant-dividend-rate}.

For $k<K$, the value of an immediate increase from $c_k$ is $\vec V^{\,k+1}$, since this value already accounts for all subsequent increases.
Proceeding backward from $k=K-1$ to $k=1$, we obtain the following obstacle equation for $\vec V^{\,k}$ in the viscosity sense:
\begin{equation}\label{HJB.S.discrete}
\begin{split}
\max\Bigl\{&
\frac{\sigma_i^2}{2}(V_i^{\,k})''(x)
+(\mu_i-c_k)(V_i^{\,k})'(x)
-(r_i+q_i)V_i^{\,k}(x)\\
&+\sum_{j\ne i}q_{ij}V_j^{\,k}(x)+c_k,\;
V_i^{\,k+1}(x)-V_i^{\,k}(x)
\Bigr\}=0,
\qquad x>0,\quad i\in E.
\end{split}
\end{equation}

For $k<K$, the continuation and action regions at rate $c_k$ in Regime $i$ are
\begin{align}
\cC_i^k
&:=\{x>0:V_i^{\,k}(x)>V_i^{\,k+1}(x)\},\\
\cD_i^k
&:=\{x>0:V_i^{\,k}(x)=V_i^{\,k+1}(x)\}.
\end{align}
By continuity in the surplus and monotonicity in the rate, $\cC_i^k$ is open and $\cD_i^k$ is its relatively closed complement in $(0,\infty)$.
Their connected components are called continuation and action bands, respectively.
At the terminal rate, we set $\cC_i^K=(0,\infty)$ and $\cD_i^K=\varnothing$.

The next proposition derives the backward recursion directly
from the control problem by treating the time of the first rate
increase as a stopping time.
At the step corresponding to rate $c_k$, we apply it to the set
of higher admissible rates $\{c_{k+1},\ldots,c_K\}$, treating
$c_k$ as the new lowest rate.

\begin{proposition}\label{prop:finite.recursion.stopping}
Let $S=\{c_k\}_{k=1,\ldots,K}$, with $c_1<\cdots<c_K=\uc$, and consider an additional rate $0\leq c_0<c_1$.
Write $\vec V^{\,1}(x)=\vec V^S(x,c_1)$ and $\vec V^{\,0}(x)=\vec V^{S\cup\{c_0\}}(x,c_0)$.
Let $X^{c_0}$ be the surplus process at constant rate $c_0$, with ruin time $\tau^{c_0}$.
Then
\begin{equation}\label{eq:finite.recursion.stopping}
V_i^{\,0}(x)=\sup_{\theta}\E_{x,i}\left[
\int_0^{\theta\wedge\tau^{c_0}}e^{-R_t}c_0\,dt
+\ind_{\{\theta<\tau^{c_0}\}}e^{-R_\theta}V_{Z_\theta}^{\,1}(X_\theta^{c_0})
\right],
\end{equation}
where $\theta$ ranges over stopping times, including $0$ and $\infty$, and the terminal term is understood to be zero on $\{\theta\geq\tau^{c_0}\}$.

Moreover, $\vec V^{\,0}$ is a viscosity solution of~\eqref{HJB.S.discrete} with $k=0$.

Set $\cC_i^0=\{x>0:V_i^{\,0}(x)>V_i^{\,1}(x)\}$ and $\cD_i^0=\{x>0:V_i^{\,0}(x)=V_i^{\,1}(x)\}$.
If every $V_i^{\,1}$ belongs to~$C^1((0,\infty))$, then every $V_i^{\,0}$ belongs to~$C^1((0,\infty))\cap C^2(\cC_i^0)$ and satisfies
\begin{equation}\label{eq:finite.recursion.smooth.fit}
(V_i^{\,0})'(s)=(V_i^{\,1})'(s),\qquad s\in\cD_i^0.
\end{equation}
If each $(V_i^{\,1})'$ is also locally Lipschitz, then so is each $(V_i^{\,0})'$, and~\eqref{HJB.S.discrete} with $k=0$ holds almost everywhere.
\end{proposition}

The proof, given in Appendix~\ref{app:finite.rates}, also applies to any admissible set $S$ with minimum $c_1>c_0$ and $\vec V^{\,1}(x)=\vec V^S(x,c_1)$.

Starting from the smooth fixed-rate value $\vec V^{\,K}$, Proposition~\ref{prop:finite.recursion.stopping} yields, by backward induction, $C^1$ value functions in the surplus variable, with locally Lipschitz derivatives and smooth fit at all positive contact points.

\begin{theorem}[Probabilistic verification]\label{thm:finite.recursion.verification}
Let $S=\{c_1,\ldots,c_K\}$ with $0\leq c_0<c_1<\cdots<c_K=\uc$, and set $\vec V^{\,1}(x)=\vec V^S(x,c_1)$ and $\vec V^{\,0}(x)=\vec V^{S\cup\{c_0\}}(x,c_0)$.
Let $\vec u$ be bounded and continuous on $[0,\infty)$ with $\vec u(0)=\vec0$, and suppose that each $u_i\in C^1((0,\infty))$ has locally absolutely continuous derivative.
Assume that for each $i\in E$ and almost every $x>0$,
\begin{equation}\label{eq:finite.recursion.verify}
\max\left\{
\bigl[(\cL^{\{c_0\}}-\mR)\vec u+c_0\vec1\bigr]_i(x),
\ V_i^{\,1}(x)-u_i(x)
\right\}=0.
\end{equation}
Then $\vec u=\vec V^{\,0}$, and the stopping problem~\eqref{eq:finite.recursion.stopping} is attained at
$$
\theta^*=\inf\{0\leq t<\tau^{c_0}:u_{Z_t}(X_t^{c_0})=V_{Z_t}^{\,1}(X_t^{c_0})\},
$$
with $\inf\varnothing=\infty$.
If contact precedes ruin, an optimal continuation on $S$ from minimum rate $c_1$ gives an optimal ratcheting strategy.
An $\varepsilon$-optimal continuation gives an $\varepsilon$-optimal ratcheting strategy.
\end{theorem}

The proof is given in Appendix~\ref{app:finite.rates}.

\section{Finiteness of the switching bands for finitely many regimes}
\label{sec:N.regimes.finite.bands}

The previous section characterizes the continuation and action regions at each dividend rate.
For computation, it is important to know whether these regions can alternate infinitely often as the surplus varies.
We show that, at each rate and in each regime, there are only finitely many switching boundaries across surplus values.
Between consecutive boundaries, the set of continuing regimes is fixed, and their value functions satisfy a linear system of ordinary differential equations.

The proof first confines all continuation regions to a common bounded surplus interval.
It then rules out accumulation of switching boundaries anywhere in that interval, including at its endpoints.

\begin{lemma}[Uniform large-surplus optimality]\label{lem:uniform.large.surplus}
There exists $x_0>0$, depending only on the model parameters and $\uc$, such that for every admissible rate set $S$ containing $\uc$,
$$
V^S(x,i,c)=V_i^{\uc}(x),
\qquad x\geq x_0,\quad i\in E,\quad c\in S.
$$
Thus an immediate increase to $\uc$ is optimal whenever $x\geq x_0$.
\end{lemma}

The proof is given in Appendix~\ref{app:large-surplus}.\\
\noindent In what follows, we call a real-valued function $f$ an \emph{exponential polynomial} if it admits a representation of the form
$$
f(x)=\sum_{k=1}^m e^{\alpha_k x}\bigl(p_k(x)\cos(\gamma_k x)+q_k(x)\sin(\gamma_k x)\bigr),
$$
where $\alpha_k,\gamma_k\in\R$ and $p_k$ and $q_k$ are real polynomials.
Each such function extends analytically through every finite point.

\begin{lemma}[No finite accumulation of continuation boundaries]
\label{lem:N.regimes.no.accumulation}
Let $a<b$ be finite. For $i\in E$, let
\[
 \mathcal B_i v=a_i v''+b_i v'-\beta_i v,
 \qquad a_i>0,\quad \beta_i>0,\quad b_i\in\mathbb R,
\]
and let $q_{ij}\geq0$ for $i\ne j$ be constants. Suppose that each $f_i$
is real analytic on an open neighborhood of $[a,b]$, and that
$w_i\in C^{1,1}([a,b])$ is nonnegative. Set
\[
 C_i=\{x\in(a,b):w_i(x)>0\},\qquad
 h_i=f_i+\sum_{j\ne i}q_{ij}w_j.
\]
Assume that $w_i\in C^2(C_i)$ and
\begin{equation}\label{eq:N.regimes.local.obstacle}
 \mathcal B_iw_i+h_i=0\quad\hbox{on }C_i,
 \qquad
 h_i\leq0\quad\hbox{on }\{w_i=0\}\cap(a,b).
\end{equation}
Then each $C_i$ and each $(a,b)\setminus C_i$ has finitely many
connected components. In particular, continuation boundaries cannot
accumulate at either endpoint.
\end{lemma}

\begin{proof} 
Suppose that some $C_i$ has infinitely many connected components.
Its boundary points have an accumulation point $s\in[a,b]$. After
restricting to one side of $s$, translating, and, if necessary,
reflecting the spatial coordinate, take $s=0$ and work on
$[0,\varepsilon]$. Reflection only changes the signs of the drift
coefficients $b_i$.

Let $J$ consist of the indices for which both $\{w_i=0\}$ and
$\{w_i>0\}$ meet every interval $(0,\eta)$. The chosen accumulation
point ensures that $J\ne\varnothing$. Since $E$ is finite, after
shrinking $\varepsilon$ the remaining indices split into sets $A$ and
$D$ such that
\[
 w_i>0\ \hbox{on }(0,\varepsilon)\quad(i\in A),
 \qquad
 w_i=0\ \hbox{on }(0,\varepsilon)\quad(i\in D).
\]
For $i\in J$, contact points converge to zero. Nonnegativity and
$C^1$ regularity imply $w_i'=0$ at every interior contact point, and
hence
\begin{equation}\label{eq:N.regimes.oscillating.data}
 w_i(0)=w_i'(0)=0,\qquad i\in J.
\end{equation}
Moreover, each $i\in J$ has infinitely many continuation components
arbitrarily close to zero: otherwise its status would be constant on
some interval $(0,\eta)$.

For $i\in A$, let $v_i$ be the solution of the analytic Cauchy problem
\begin{equation}\label{eq:N.regimes.analytic.background}
 \mathcal B_iv_i+\sum_{\substack{j\in A\\j\ne i}}q_{ij}v_j+f_i=0,
 \qquad v_i(0)=w_i(0),\quad v_i'(0)=w_i'(0).
\end{equation}
This linear system has an analytic solution in a neighborhood of zero.
Set $z_i=w_i-v_i$ for~$i\in A$. Subtracting
\eqref{eq:N.regimes.analytic.background} from the equations for $w_i$
gives
\begin{equation}\label{eq:N.regimes.background.remainder}
 \mathcal B_i z_i+
 \sum_{\substack{j\in A\\j\ne i}}q_{ij}z_j+
 \sum_{j\in J}q_{ij}w_j=0,
 \qquad z_i(0)=z_i'(0)=0.
\end{equation}
For $i\in J$, define
\begin{equation}\label{eq:N.regimes.effective.forcing}
 F_i=f_i+\sum_{j\in A}q_{ij}v_j,
 \qquad
 R_i=\sum_{\substack{j\in J\\j\ne i}}q_{ij}w_j+
       \sum_{j\in A}q_{ij}z_j.
\end{equation}
Then $F_i$ is analytic and $h_i=F_i+R_i$.
When $A=\varnothing$, the corresponding vectors and sums are omitted.
Notice that no analyticity of the unknown functions $w_i$, $i\in A$,
has been assumed: only the auxiliary Cauchy solution $v_A$ is analytic.

We next establish an estimate valid across all contact and continuation
sets. Since $w_i\in C^{1,1}$ and $w_i'=0$ on $\{w_i=0\}$,
\[
 w_i''=0\quad\hbox{for almost every }x\in\{w_i=0\}.
\]
Indeed, the derivative of the Lipschitz function $w_i'$ vanishes almost
everywhere on its zero set. Thus, with
$\chi_i=\mathbf 1_{\{w_i>0\}}$, the equations for $i\in J$ can be
written almost everywhere as
\begin{equation}\label{eq:N.regimes.measurable.ODE}
 a_iw_i''=\chi_i\bigl(-b_iw_i'+\beta_iw_i-R_i-F_i\bigr).
\end{equation}
Let $y=(w_J,z_A)$. Equations
\eqref{eq:N.regimes.background.remainder} and
\eqref{eq:N.regimes.measurable.ODE}, together with their zero Cauchy
data, yield a constant $C$ such that
\[
 \|y(x)\|+\|y'(x)\|
 \leq C\int_0^x
 \bigl(\|y(t)\|+\|y'(t)\|+\|F(t)\|\bigr)\,dt,
 \qquad 0\leq x\leq\varepsilon.
\]
All coefficients are bounded, including the indicators $\chi_i$.
Gronwall's inequality therefore gives
\begin{equation}\label{eq:N.regimes.gronwall}
 \|y(x)\|+\|y'(x)\|
 \leq C e^{Cx}\int_0^x\|F(t)\|\,dt.
\end{equation}

If all $F_i$, $i\in J$, vanish identically near zero, then
\eqref{eq:N.regimes.gronwall} gives $y=0$ there, contradicting the
definition of $J$. Otherwise, let
\[
 m=\min_{\substack{i\in J\\F_i\not\equiv0}}
       \operatorname{ord}_0 F_i<\infty.
\]
Analyticity implies $F=O(x^m)$ and, for some $i_0\in J$,
\[
 F_{i_0}(x)=\kappa x^m+O(x^{m+1}),\qquad \kappa\ne0.
\]
It follows from \eqref{eq:N.regimes.gronwall} that
$y'=O(x^{m+1})$. Integrating once more and using $y(0)=0$, we obtain
\begin{equation}\label{eq:N.regimes.two.order.gain}
 y(x)=O(x^{m+2}),\qquad R_i(x)=O(x^{m+2})\quad(i\in J).
\end{equation}
Consequently,
\begin{equation}\label{eq:N.regimes.fixed.sign}
 h_{i_0}(x)=\kappa x^m+O(x^{m+1})
\end{equation}
has a fixed strict sign for all sufficiently small $x>0$.

If this sign is positive, the contact inequality in
\eqref{eq:N.regimes.local.obstacle} implies $w_{i_0}>0$ throughout a
punctured neighborhood of zero, contrary to $i_0\in J$.
If the sign is negative, choose a continuation component
$(\alpha,\gamma)$ with
$0<\alpha<\gamma<\varepsilon$ contained in that neighborhood.
Such a component exists because $i_0\in J$.
The function $w_{i_0}$ vanishes at its endpoints and has a positive
interior maximum at some $x_*$. At that point,
\[
 h_{i_0}(x_*)=
 \beta_{i_0}w_{i_0}(x_*)-a_{i_0}w_{i_0}''(x_*)
 \geq\beta_{i_0}w_{i_0}(x_*)>0,
\]
a contradiction. This excludes all finite accumulation points and
proves finiteness of the continuation components. Their complements
also have finitely many connected components.
\end{proof}

\begin{theorem}[Finite switching bands]\label{thm:N.regimes.finite.bands}
Let $S=\{c_1,\ldots,c_K\}$ with $0\leq c_1<\cdots<c_K=\uc$, and write $\vec V^{\,k}(x)=\bigl(V^S(x,i,c_k)\bigr)_{i\in E}$.
For every $k<K$ and $i\in E$, the continuation and action regions $\cC_i^k$ and $\cD_i^k$ have finitely many connected components.
For each $k$, there is a finite partition of $(0,\infty)$, common to all regimes, on whose open intervals each $V_i^{\,k}$ agrees with an exponential polynomial.
\end{theorem}

\begin{proof}
We work backward from $k=K$.
At the maximum rate, the value solves a constant-coefficient linear system with constant forcing, so each $V_i^{\,K}$ is an exponential polynomial.

Lemma~\ref{lem:uniform.large.surplus} gives a single $x_0$ above which all rate levels have the same value.
Thus all continuation bands lie in $(0,x_0)$.

Fix $k<K$ and suppose that the functions $V_i^{\,k+1}$ are exponential polynomials on the open intervals of a finite common partition.
Set $w_i=V_i^{\,k}-V_i^{\,k+1}$ and restrict that partition to~$(0,x_0)$.
On each interval, we apply Lemma~\ref{lem:N.regimes.no.accumulation} with $a_i=\sigma_i^2/2$, $b_i=\mu_i-c_k$, $\beta_i=r_i+q_i$, and
$$
f_i=\bigl[(\cL^{\{c_k\}}-\mR)\vec V^{\,k+1}+c_k\vec 1\bigr]_i.
$$
Each branch of $\vec V^{\,k+1}$ extends analytically past the endpoints of its interval, so $f_i$ does too.

Where $w_i>0$, substituting $V_i^{\,k}=V_i^{\,k+1}+w_i$ into the continuation equation gives $\mathcal B_iw_i+h_i=0$, with $h_i$ as in Lemma \ref{lem:N.regimes.no.accumulation}.
At a contact point inside the interval, $V_i^{\,k+1}$ touches $V_i^{\,k}$ from below.
Using it as a test function in~\eqref{HJB.S.discrete} gives $h_i\leq0$ at that point.

It remains to check regularity at the endpoints of each interval.
The functions $w_i$, $w_i'$ and $f_i$ are bounded there, so the continuation equation bounds $w_i''$ where $w_i>0$.
On the contact set, smooth fit gives $w_i'=0$, and hence $w_i''=0$ almost everywhere on that set.
Since $w_i'$ is locally Lipschitz by Proposition~\ref{prop:finite.recursion.stopping}, the bound on $w_i''$ makes $w_i'$ Lipschitz on the interval and allows it to extend to both endpoints.
Lemma~\ref{lem:N.regimes.no.accumulation} therefore applies on each closed partition interval.
There are finitely many intervals and partition points, so both $\cC_i^k$ and $\cD_i^k$ have finitely many components.

Now split the partition intervals at the continuation boundaries for all regimes.
On each resulting interval, the action regimes have value $V_i^{\,k+1}$, and the values in the continuing regimes solve a constant-coefficient linear system with these known exponential polynomials as forcing.
Variation of constants shows that its solutions are exponential polynomials as well.
Adding $(x_0,\infty)$, where the value is the fixed-rate value $V_i^{\uc}$, gives the required finite common partition at level $k$.
\end{proof}

\section{Approximation of the continuous-rate problem and spatial regularity}
\label{subsec:continuous.rate.approximation}

We return to the case $S=[\lc,\uc]$ and first show that restricting dividend rates to a finite grid gives a value error bounded uniformly by a constant times the grid spacing.
We then use smooth fit to obtain a derivative bound that is independent of the grid and pass it to the continuous-rate value.
\begin{proposition}[Finite-grid approximation]\label{prop:discrete.rate.approximation}
Assume $\lc<\uc$ and, for $n\geq1$, set
$$
\delta_n=\frac{\uc-\lc}{2^n},
\qquad S_n=\{\lc+k\delta_n:k=0,\ldots,2^n\}.
$$
For $c\in[\lc,\uc]$, let $\pi_n(c)=\min\{d\in S_n:d\geq c\}$ and set $\widetilde V_n(x,i,c)=V^{S_n}(x,i,\pi_n(c))$.
Then $\widetilde V_n$ increases to $V^{[\lc,\uc]}$ uniformly on $[0,\infty)\times E\times[\lc,\uc]$ as $n\to\infty$.
More precisely,
\begin{equation}\label{eq:discrete.rate.error.uniform}
0\leq V^{[\lc,\uc]}(x,i,c)-\widetilde V_n(x,i,c)
\leq (L+\lr^{-1})\delta_n,
\end{equation}
where $L$ is the Lipschitz constant in the rate variable from Proposition~\ref{prop.glob.lipschitz}.
\end{proposition}

\begin{proof}
Since $S_n\subseteq S_{n+1}$ and $c\leq\pi_{n+1}(c)\leq\pi_n(c)$, every strategy admissible for $\widetilde V_n(x,i,c)$ is also admissible for $\widetilde V_{n+1}(x,i,c)$ and for $V^{[\lc,\uc]}(x,i,c)$.
Thus $\widetilde V_n$ is nondecreasing in $n$ and bounded above by the continuous-rate value.

Fix $n$ and $c$, put $a=\pi_n(c)$, and take any $C\in\Pi_a^{[\lc,\uc]}$.
Round each rate down to the grid by setting $D_t^{(n)}=\max\{d\in S_n:d\leq C_t\}$.
Rounding preserves adaptedness, monotonicity and right-continuity, and $D_0^{(n)}\geq a$ because $a$ is a grid point.
Hence $D^{(n)}\in\Pi_a^{S_n}$ and $0\leq C_t-D_t^{(n)}<\delta_n$.

Under the same driving noises, the lower rates of $D^{(n)}$ keep its surplus at least as high as that of $C$, so ruin occurs no earlier.
Using $R_t\geq\lr t$, we obtain
$$
J(x,i;C)\leq J(x,i;D^{(n)})+{\delta_n}/{\lr}
\leq\widetilde V_n(x,i,c)+{\delta_n}/{\lr}.
$$
Taking the supremum over $C$ bounds the error at the grid point $a$.
Since $0\leq a-c<\delta_n$, the Lipschitz estimate in the rate variable then gives
$$
V^{[\lc,\uc]}(x,i,c)-\widetilde V_n(x,i,c)
\leq L(a-c)+{\delta_n}/{\lr}
\leq (L+\lr^{-1})\delta_n.
$$
The bound is uniform and tends to zero as $n\to\infty$.
\end{proof}

We next use the finite-rate approximation to obtain
regularity of the continuous-rate value function in the
surplus variable. Write
\[
V_i(x,c)
:=
V^{[\lc,\uc]}(x,i,c),
\qquad i\in E.
\]

\begin{proposition}\label{prop:continuous.rate.C1.x}
For every $i\in E$ and $c\in[\lc,\uc]$, the function
$V_i(\cdot,c)$ belongs to $C^1((0,\infty))$.
Moreover, there exists a constant $\kappa>0$, such that
\[
|\partial_xV_i(x,c)-\partial_xV_i(y,c)|
\leq
\kappa|x-y|,
\qquad
x,y>0,\quad i\in E,\quad c\in[\lc,\uc].
\]
and $\partial_xV_i$ is continuous on $(0,\infty)\times[\lc,\uc].$

\end{proposition}

\begin{proof}
Let $S=\{c_1,\ldots,c_K\}\subset[\lc,\uc]$ be a finite rate set with $c_1<\cdots<c_K=\uc$, and write $V_i^{\,k}(x)=V^S(x,i,c_k)$.
The boundedness and Lipschitz estimates give
$$
0\leq V_i^{\,k}\leq{\uc}/{\lr},
\qquad 0\leq (V_i^{\,k})'\leq L,
$$
where $L$ is independent of $S$.
The continuation equation therefore gives a bound $|(V_i^{\,k})''|\leq\kappa$ on $\cC_i^k$, with the same $\kappa$ for all grids, levels and regimes.
The fixed-rate equation gives the same bound on $(0,\infty)$ at $k=K$.

By Proposition~\ref{prop:finite.recursion.stopping}, the first derivatives are locally Lipschitz and smooth fit gives $(V_i^{\,k})'=(V_i^{\,k+1})'$ on $\cD_i^k$.
The difference of these first derivatives thus has derivative zero almost everywhere on $\cD_i^k$, since a locally Lipschitz function has derivative zero almost everywhere on its zero set.
Hence the second derivatives agree almost everywhere on $\cD_i^k$.

Starting from $k=K$ and working backward, we obtain $|(V_i^{\,k})''|\leq\kappa$ almost everywhere on $(0,\infty)$.
Integrating this bound gives
\begin{equation}\label{eq:finite.uniform.derivative.bound}
|(V_i^{\,k})'(y)-(V_i^{\,k})'(x)|\leq\kappa|y-x|,
\qquad x,y>0.
\end{equation}

We now pass to the continuous-rate value.
The uniform Lipschitz bound~\eqref{eq:finite.uniform.derivative.bound} on the surplus derivatives gives, for $x,h>0$,
$$
\left|
\partial_x\widetilde V_n(x,i,c)
-\frac{\widetilde V_n(x+h,i,c)-\widetilde V_n(x,i,c)}{h}
\right|
\leq \frac{\kappa h}{2}.
$$
For $m\geq n$, Proposition~\ref{prop:discrete.rate.approximation} gives
$$
0\leq\widetilde V_m-\widetilde V_n\leq (L+\lr^{-1})\delta_n.
$$
Applying the preceding estimate at levels $n$ and $m$, we obtain
$$
\|\partial_x\widetilde V_n-\partial_x\widetilde V_m\|_\infty
\leq\kappa h+\frac{(L+\lr^{-1})\delta_n}{h},
$$
where the norm is taken over $(0,\infty)\times E\times[\lc,\uc]$.
Minimizing over $h>0$ gives
$$
\|\partial_x\widetilde V_n-\partial_x\widetilde V_m\|_\infty
\leq 2\sqrt{\kappa(L+\lr^{-1})\delta_n}.
$$
Thus the surplus derivatives converge uniformly.
For each fixed $i$ and $c$, passing to the limit in the fundamental theorem of calculus identifies the limit as $\partial_x V_i(\cdot,c)$, which retains the Lipschitz constant $\kappa$.
Passing to the limit in the forward-difference estimate shows that the forward differences of $V_i$ converge uniformly to $\partial_x V_i$ as $h\downarrow0$.
Since these forward differences are continuous in $(x,c)$, so is $\partial_x V_i$.
\end{proof}

\begin{remark}\normalfont
The preceding result leaves open the question of global $C^2$ regularity with respect to the surplus variable.
In the presence of regime switching, the optimal strategy need not be characterized by a single switching boundary, and the second surplus derivatives of the value function may fail to match across action and continuation bands.
The numerical example below investigates this possibility.\hfill $\diamond$
\end{remark}

\section{Numerical examples}
\label{sec:numerical examples}

We illustrate the switching-band structure of the optimal policy and investigate whether the spatial regularity established in Proposition~\ref{prop:continuous.rate.C1.x} extends to the second surplus derivative.

We consider a two-regime model with the parameters given in Figure~\ref{fig:ratcheting.regions}.
We approximate~$S$ by uniform rate grids of spacing $\Delta c$ and solve~\eqref{HJB.S.discrete} backwards, using exponentially fitted finite differences with surplus spacing $\Delta x$ and policy iteration.
We use the analytic fixed-rate value~$\vec V^{\uc}$ at the highest rate and apply the spatial stencil to the difference from this value.
To choose the right boundary of the grid, we check the discrete obstacle inequality in both regimes at the first omitted node and use an analytic bound on the slope of $\vec V^{\uc}$ to check the inequality farther to the right.
The largest right boundary used in the computation was $x=126.45$, and the maximum discrete complementarity residual was below $10^{-9}$ on all five grids. \footnote{
The figures were generated using the interactive web application~\cite{DAuria2026Ratcheting}, which also allows the reader to explore the sensitivity of the switching regions and the second derivatives of the value function to changes in the model parameters. We encourage the reader to use the application to gain further insight into the structure of the respective optimal dividend strategies. }

Figure~\ref{fig:ratcheting.regions} shows the computed continuation and action regions in the two regimes.
In Regime~1 the computed policy is characterized by a single surplus threshold at each rate $c<\uc$.
In Regime~2, however, at $c=11.5$ there is a continuation band near ruin and a second continuation band extending approximately from $x=1.6$ to $x=13.1$.
As the surplus increases, the computed policy alternates between continuation, action, continuation and action.
Thus an immediate increase of the dividend rate may be optimal at a lower surplus but not at a higher one.
This illustrates the more general band structure described in Theorem~\ref{thm:N.regimes.finite.bands}.

\begin{figure}[!htbp]
\centering
\input{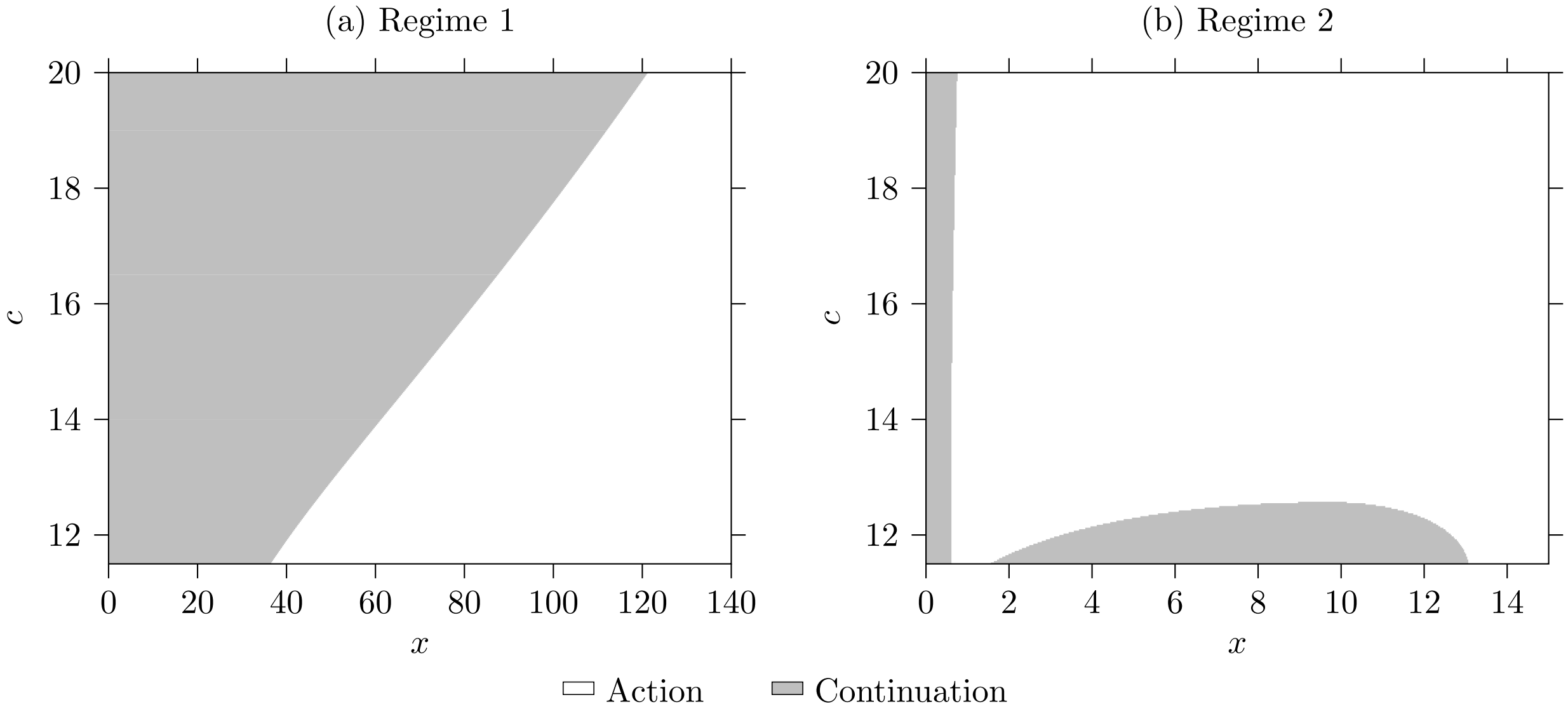}
\caption{Continuation and action regions for $S=[11.5,20]$, $(\mu_1,\mu_2)=(11,38)$, $(\sigma_1,\sigma_2)=(4,1.5)$, $r_1=r_2=0.04$, $q_{12}=0.30$ and $q_{21}=0.023$, computed with $\Delta x=\Delta c=0.025$.
Note the two continuation bands in Regime~2 for low dividend rates and the different surplus scales in the two panels.}
\label{fig:ratcheting.regions}
\end{figure}

We now examine the second surplus derivative in Regime~2 at $c=11.5$, near the right endpoint of the second continuation band, at $x\simeq13.08$.
Immediately to the right of this boundary, the computed value agrees with the fixed-rate value $V_2^{\uc}$, corresponding to an immediate increase to the maximum dividend rate.
At the same surplus and current dividend rate, Regime~1 is still in its continuation region.

Figure~\ref{fig:ratcheting.curvature} shows centered second differences of the value function, omitting stencils that cross the boundary.
The curvature estimates on the continuation and action sides are close to $-0.0065$ and $-0.0130$, respectively, and Table~\ref{tab:ratcheting.curvature} shows that they remain so under grid refinement.

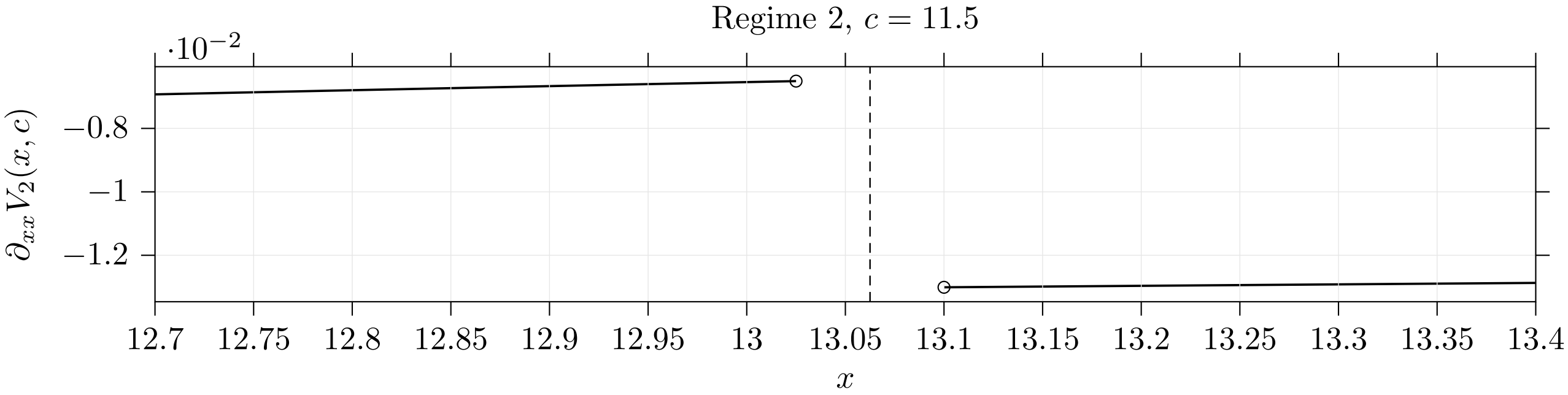
\begin{figure}[!htb]
\centering
\begingroup
\centering
\begin{tikzpicture}
\begin{axis}[
  width=\linewidth, height=0.25\linewidth,
  xmin=12.7, xmax=13.4,
  ymin=-0.013464242344528317, ymax=-0.006054200650193488,
  axis lines=box, axis on top, enlargelimits=false, clip=true,
  axis line style={black,line width=.4pt}, tick style={black,line width=.4pt},
  tick align=outside, minor tick num=0,
  grid=major, major grid style={black!10,line width=.25pt},
  tick label style={font=\small}, label style={font=\small}, title style={font=\small},
  xlabel={$x$}, ylabel={$\partial_{xx} V_2(x,c)$},
  title={Regime 2, $c=11.5$},
  unbounded coords=jump
]
\addplot[draw=none,forget plot] coordinates {(12.7,-0.013464242344528317) (13.4,-0.006054200650193488)};
\draw[black,line width=.45pt,densely dashed] (axis cs:13.0625,-0.013464242344528317) -- (axis cs:13.0625,-0.006054200650193488);
\addplot[black,solid,line width=.7pt,mark=none,forget plot] coordinates {
  (12.700000000000001,-0.0069270376736390435)
  (12.725000000000001,-0.006894041425167798)
  (12.75,-0.0068611900295364)
  (12.775,-0.0068284828442672285)
  (12.8,-0.006795919229688959)
  (12.825000000000001,-0.006763498548933651)
  (12.850000000000001,-0.006731220167920728)
  (12.875,-0.006699083455342647)
  (12.9,-0.006667087782653983)
  (12.925,-0.006635232524063611)
  (12.950000000000001,-0.006603517056514186)
  (12.975000000000001,-0.006571940759676164)
  (13,-0.006540503015935234)
  (13.025,-0.006509203210371942)
  (13.05,nan)
  (13.075000000000001,nan)
  (13.100000000000001,-0.013009239784349862)
  (13.125,-0.01299767935953392)
  (13.15,-0.01298612920767967)
  (13.175,-0.012974589319658227)
  (13.200000000000001,-0.012963059686348824)
  (13.225000000000001,-0.012951540298638799)
  (13.25,-0.012940031147423587)
  (13.275,-0.012928532223606709)
  (13.3,-0.012917043518099773)
  (13.325000000000001,-0.012905565021822466)
  (13.350000000000001,-0.012894096725702542)
  (13.375,-0.012882638620675815)
  (13.4,-0.012871190697686153)
};
\addplot[black,only marks,mark=o,mark size=1.8pt,mark options={solid,fill=white},forget plot] coordinates {
  (13.025,-0.006509203210371942)
  (13.100000000000001,-0.013009239784349862)
};
\end{axis}
\end{tikzpicture}
\par\smallskip
{\footnotesize Dashed: switching boundary at the selected rate.\par}
\par
\endgroup
\caption{Estimated second surplus derivative in Regime~2
at $c=11.5$, with the parameters of
Figure~\ref{fig:ratcheting.regions},
computed with $\Delta x=\Delta c=0.025$.
The dashed line marks the estimated switching boundary ($x\simeq13.06$), and the circles mark the curvature estimates at distance $3\Delta x/2$ on either side of it.}
\label{fig:ratcheting.curvature}
\end{figure}

Table~\ref{tab:ratcheting.curvature} reports the estimated switching boundary, taken as the midpoint between the last continuation node and the first action node to its right, and the curvature estimates at distance~$3\Delta x/2$ on either side of this midpoint.
The difference between the two curvature estimates remains close to $0.0065$ under refinement of both grids, even as the sampling points approach the estimated boundary.

The differential equations also provide an explanation of the observed curvature difference.
Consider the exact finite-rate problem with $c_1=11.5$ and $c_K=\uc=20$, and suppose that a continuation band in Regime~2 ends at $b$, with $V_2^{\,1}=V_2^{\uc}$ on an interval immediately to its right.
Value matching and smooth fit imply that the two branches have the same value and first derivative at $b$.
Subtracting the fixed-rate equation~\eqref{Vc.ODE} from the continuation equation in~\eqref{HJB.S.discrete} and taking the limit at $b$ from the left gives
\begin{equation}
\label{eq:numerical.curvature.jump}
\frac{\sigma_2^2}{2}\bigl((V_2^{\,1})''(b-)-(V_2^{\uc})''(b)\bigr)
={}(\uc-c_1)\bigl(1-(V_2^{\uc})'(b)\bigr)-q_{21}\bigl(V_1^{\,1}(b)-V_1^{\uc}(b)\bigr).
\end{equation}
The last term is specific to regime switching and accounts for the value of retaining the possibility of paying dividends at a rate lower than $\uc$ upon switching to Regime~1.
Matching the values and first derivatives in Regime~2 does not require the corresponding values in Regime~1 to coincide.
Thus smooth fit in the first derivative does not imply that the right-hand side of~\eqref{eq:numerical.curvature.jump} vanishes.
Evaluating the right-hand side numerically at the finest-grid estimate of the boundary and dividing by $\sigma_2^2/2$ gives $0.00651$, in close agreement with the curvature difference in Table~\ref{tab:ratcheting.curvature}.

\begin{table}[!ht]
\centering
\caption{Curvature estimates on the continuation and action sides of the switching boundary near $x=13.08$ in Regime~2 at $c=11.5$.}
\label{tab:ratcheting.curvature}
{\footnotesize \begin{tabular}{rrrrr}
\hline
$\Delta x$ & $\Delta c$ & Boundary estimate & Continuation & Action \\
\hline
$0.025$ & $0.025$ & $13.06250$ & $-0.00651$ & $-0.01301$ \\
$0.0125$ & $0.025$ & $13.08125$ & $-0.00646$ & $-0.01301$ \\
$0.0125$ & $0.0125$ & $13.08125$ & $-0.00646$ & $-0.01301$ \\
$0.00625$ & $0.0125$ & $13.08438$ & $-0.00645$ & $-0.01301$ \\
$0.00625$ & $0.00625$ & $13.08438$ & $-0.00645$ & $-0.01301$ \\
\hline
\end{tabular}}
\end{table}

The persistence of the curvature difference under refinement of both the surplus and dividend-rate grids provides numerical evidence that the continuous-rate value function need not be $C^2$ in the surplus variable.
This contrasts with the one-regime Brownian ratcheting problem, in which the second surplus derivative is continuous in the cases where an increasing optimal ratcheting curve is established, cf.\ \citet[Propositions~5.14 and~5.18]{AAM22}.
The numerical example thus suggests that the $C^{1,1}$ regularity established in Proposition~\ref{prop:continuous.rate.C1.x} is sharp in the sense that the value function need not be $C^2$ in the surplus variable.\\

A further example, with the parameters given in
Figure~\ref{fig:ratcheting.island}, illustrates both the band
structure at fixed dividend rates and the geometry of the
continuation region in the joint $(x,c)$-space.
In Regime~2, the computed continuation region has two connected
components, one of which is bounded and entirely surrounded
by the action region.
For dividend rates whose horizontal sections intersect this
island, there are two continuation intervals, one adjacent
to ruin and one inside the island, and two action intervals.
As the surplus increases, the computed policy alternates
between continuation, action, continuation and action..

The presence of multiple continuation intervals at a fixed
dividend rate contrasts with the single-threshold policies
proved optimal for the one-regime Brownian model with finitely
many admissible dividend rates by
\citet[Theorem~5.4]{AAM22}.
Compared with Figure~\ref{fig:ratcheting.regions}, the additional
geometric feature here is that the second continuation band
belongs to a separate connected component in the joint state
space.

\begin{figure}[!htbp]
\centering
\input{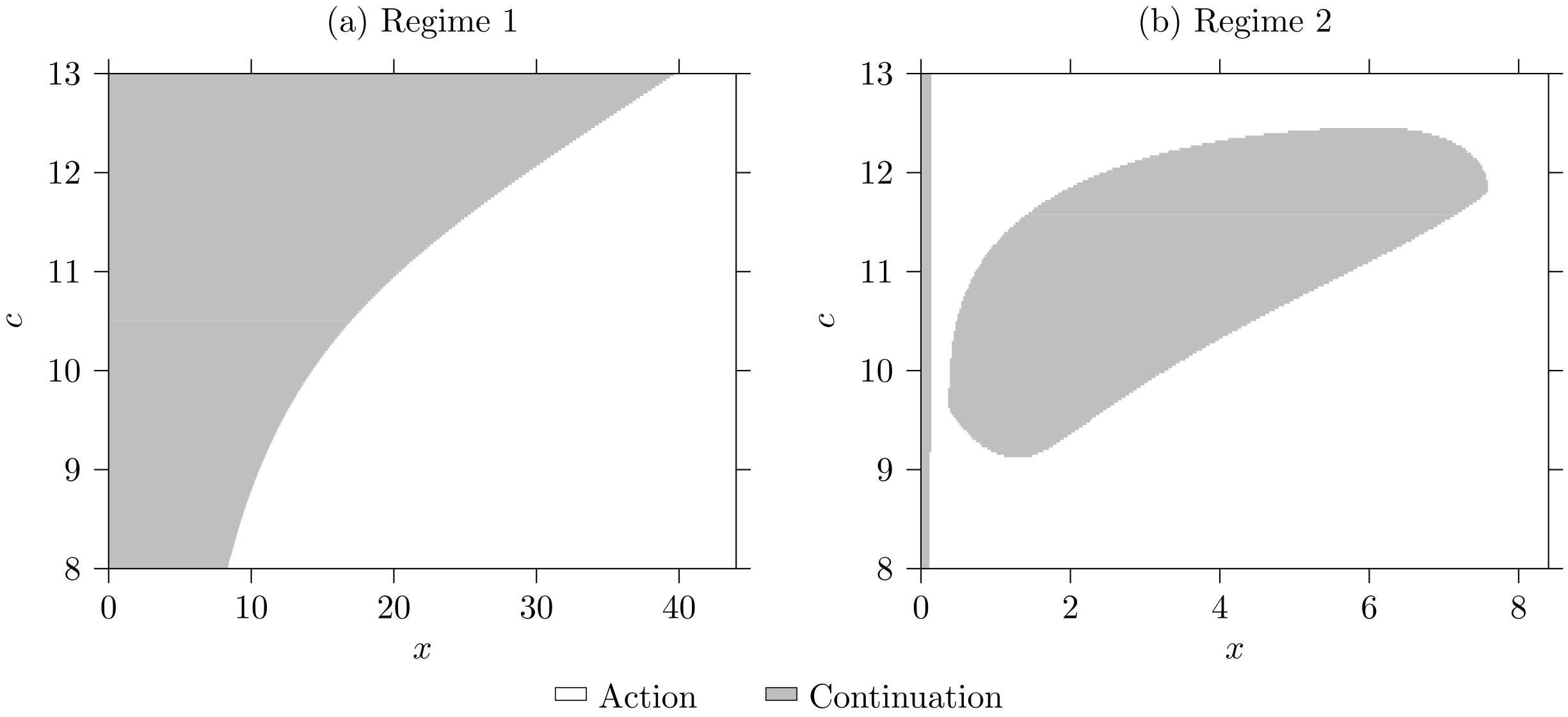}
\caption{Continuation and action regions for $S=[8,13]$, $(\mu_1,\mu_2)=(11,80)$, $(\sigma_1,\sigma_2)=(2.6,1.2)$, $r_1=r_2=0.04$, $q_{12}=0.30$ and $q_{21}=0.023$.
In Regime~2, the computed continuation region forms an island surrounded by the action region. Note again the different surplus scales in the two panels.}
\label{fig:ratcheting.island}
\end{figure}

\section{Conclusions and open problems}
\label{sec:conclusions}

We have studied the optimal ratcheting of dividends in a Markov-modulated Brownian risk model, characterizing the value function through a coupled system of HJB equations.
For finitely many admissible dividend rates, we have established the finiteness of the switching bands and the piecewise exponential-polynomial structure of the value functions.
The finite-rate approximation also yields spatial $C^{1,1}$ regularity for the continuous-rate value function.

The numerical examples suggest that regime switching may fundamentally alter both the geometry of the continuation and action regions and the regularity of the value function across their boundaries.
In particular, continuation regions may exhibit isolated components, and the second surplus derivatives may fail to match across switching boundaries.

A natural direction for further research is to investigate the topology of these regions, their dependence on the model parameters and the regularity of their boundaries.
In the one-regime Brownian model, \citet{AAM22} characterize candidate optimal ratcheting curves through an ordinary differential equation.
It would be interesting to investigate whether a similar approach can be developed in the presence of regime switching, where the boundaries need not be described by a single curve in each regime. Other directions of interest would be to extend the analysis to surplus processes of spectrally negative Lévy type and the inclusion of capital injections (cf.\ \cite{wang2025optimal,yan2026optimal,sun2026spectrally}), and to situations where the states of the exogenous Markov states are not known but need to be estimated from the recent history of the process, see e.g.\ \cite{leobacher} and \cite{deAngelis} for a respective analysis in the non-ratcheting case. Also, a relaxation of the ratcheting constraint to allow for occasional resets when facing near bankruptcy could be interesting, see e.g.\ \cite{roch2026optimal}.

\appendix

\section{Proofs of the basic results}
\label{app:basic.results}

Throughout this appendix, discounted continuation terms
are understood to be zero on the event that the corresponding
stopping time is infinite.

\begin{proof}[Proof of Lemma~\ref{lem:lim.v.c}]
Under a common realization of the driving processes, the surplus processes starting from different initial values differ only by their initial surplus.
By continuity of the surplus paths, the corresponding ruin times $\tau_x$ increase to infinity almost surely as $x\to\infty$.
Hence, by the monotone convergence theorem,
$$
\lim_{x\to\infty}V^{\{c\}}(x,z,c)
=c\,\E_z\left[\int_0^\infty e^{-R_s}\,ds\right].
$$
Set $\rho(z)=\E_z\left[\int_0^\infty e^{-R_s}\,ds\right]$ and let $J_1$ be the first jump time of the Markov chain.
By conditioning on $J_1$ and the subsequent regime, we obtain
$$
\rho(z)=\frac{1}{r(z)+q(z)}
+\frac{1}{r(z)+q(z)}\sum_{z'\neq z}q_{zz'}\rho(z').
$$
In matrix form, this reads $(\mR-\mQ)\vec\rho=\vec 1$.
Since $\mR-\mQ$ is strictly diagonally dominant, it is invertible, and therefore $\vec\rho=(\mR-\mQ)^{-1}\vec 1$.
\end{proof}

To prove Proposition~\ref{prop.glob.lipschitz}, we first establish the
following three lemmas.

\begin{lemma}\label{lem:upperbound.by.max.V.x}
Let $z\in E$.
For every $c\in S$, and $0\le x_1\le x_2$,
\begin{equation}\label{eq:upperbound.by.max.V.x}
V^S(x_2,z,c)-V^S(x_1,z,c)
\le \max_{\tilde z\in E}V^S(x_2-x_1,\tilde z,c).
\end{equation}
\end{lemma}

\begin{proof}
Let $\varepsilon>0$ and choose $C\in\Pi_c^S$ such that $J(x_2,z;C)\geq V^S(x_2,z,c)-\varepsilon$.
Apply the same strategy $C$ to the two surplus processes starting from $x_1$ and $x_2$, and denote their ruin times by $\tau_1$ and $\tau_2$, respectively.
Since $X_t^{x_2,C}-X_t^{x_1,C}=x_2-x_1$, we have $\tau_1\leq\tau_2$ and, on the event $A=\{\tau_1<\infty\}$, $X_{\tau_1}^{x_2,C}=x_2-x_1$.
On $A^c$ both ruin times are infinite and the accumulated dividends coincide.
Hence,
$$
\begin{aligned}
V^S(x_2,z,c)-V^S(x_1,z,c)
&\leq J(x_2,z;C)-J(x_1,z;C)+\varepsilon\\
&=\E_{x_2,z}\left[\int_{\tau_1}^{\tau_2}e^{-R_t}C_t\,dt;A\right]+\varepsilon\\
&\leq\E_{x_2,z}\left[e^{-R_{\tau_1}}V^S(x_2-x_1,Z_{\tau_1},C_{\tau_1});A\right]+\varepsilon\\
&\leq\max_{\tilde z\in E}V^S(x_2-x_1,\tilde z,c)+\varepsilon,
\end{aligned}
$$
where the second inequality follows by conditioning on $\mathcal F_{\tau_1}$, using the strong Markov property of the uncontrolled process and the admissibility of the shifted control.
The last inequality follows from $C_{\tau_1}\geq c$ on $A$ and the monotonicity of $V^S$ with respect to the dividend rate.
Letting $\varepsilon\downarrow0$ proves the result.
\end{proof}

\begin{lemma}\label{lem:V.Lipschitz.in.x}
There exists $L>0$ such that, for all $x\ge0$, $z\in E$, and $c\in S$,
\begin{equation}\label{eq:V.Lipschitz.in.x}
0\le V^S(x,z,c)\le L x .
\end{equation}
\end{lemma}

\begin{proof}
We prove the upper bound as the lower bound is immediate.
Choose $\beta>0$ so large that
\begin{equation}\label{eq:choice.beta}
-\frac12\sigma_i^2\beta^2+\mu_i^+\beta+\lr<0,
\qquad i\in E,
\end{equation}
with $\lr =\min_{i\in E} r(i)>0$ as defined in Proposition \ref{Monotone Optimal Value Function}.
This can always be done as the number of states is finite and the quadratic function diverges to $-\infty$ as $\beta\to\infty$.
Let
$$
w(x):=\frac{\uc}{\lr}(1-e^{-\beta x}),\qquad x\ge0.
$$
We have that $0 \le w(x)\le (\uc/\lr) (\beta x \wedge 1)$ for $x\ge 0$,
and, thanks to the choice of $\beta$ in~\eqref{eq:choice.beta}, $\forall i\in E$, $c\in[0,\uc]$, and $x\ge0$,
\begin{equation}\label{eq:bound.w}
\begin{aligned}
\clL w(x,i,c)
&:=\frac12\sigma_i^2w''(x) + (\mu_i-c)w'(x) - \lr w(x) + c\\
&\;=\frac{\uc}{\lr} e^{-\beta x} \left(-\frac12\sigma_i^2\beta^2 +(\mu_i-c)\beta +\lr \right) - (\uc - c)
\le 0.
\end{aligned}
\end{equation}

Fix $C\in\Pi_c^S$.
Applying Itô's formula for Markov-modulated diffusions (see \citet[Eqn.~(4)]{DAuria2012}) to $e^{-\lr t}w(X_t^C)$ up to $t\wedge\tau$ and adding the accumulated discounted dividends, we obtain
$$
\begin{aligned}
\E_{x,z}\left[e^{-\lr(t\wedge\tau)}w(X^C_{t\wedge\tau})
+\int_0^{t\wedge\tau}e^{-\lr s}C_s\,ds\right]
&=w(x)+\E_{x,z}\left[\int_0^{t\wedge\tau}e^{-\lr s}\clL w(X_s^C,Z_s,C_s)\,ds\right]\\
&\leq w(x).
\end{aligned}
$$
There is no switching term since $w$ depends only on the surplus, and the stochastic integral has zero expectation since $w'$ and $\sigma$ are bounded.
The inequality follows from~\eqref{eq:bound.w}.
Since $w\geq0$ and $R_s\geq\lr s$, letting $t\to\infty$ and using monotone convergence gives
$$
J(x,z;C)\leq w(x)\leq(\uc/\lr)\beta x.
$$
Taking the supremum over $C\in\Pi_c^S$ proves the result with $L=(\uc/\lr)\beta$.
\end{proof}

\begin{lemma}\label{lem:upperbound.by.max.V.c}
There exists $L>0$ such that, for every $x\geq0$,
$z\in E$, and $c_1,c_2\in S$ with $c_1\leq c_2$,
\begin{equation}\label{eq:upperbound.by.max.V.c}
V^S(x,z,c_1)-V^S(x,z,c_2)
\le L(c_2-c_1).
\end{equation}
\end{lemma}

\begin{proof}
We use a coupling argument similar to that in the proof of Lemma~\ref{lem:upperbound.by.max.V.x}.
Fix $x\geq0$, $z\in E$, and $c_1,c_2\in S$ with $c_1\leq c_2$.
Given $\varepsilon>0$, choose $C_1\in\Pi^S_{c_1}$ such that $J(x,z;C_1)\geq V^S(x,z,c_1)-\varepsilon$.
Define $C_{2,t}:=\max\{c_2,C_{1,t}\}$ for $t\geq0$.
Then $C_2\in\Pi^S_{c_2}$ and $0\leq C_{2,t}-C_{1,t}\leq c_2-c_1$.

Consider the controlled surplus processes $X^{C_1}$ and $X^{C_2}$ driven by the same Brownian motion and regime chain, both starting from $(x,z)$, and denote their ruin times by $\tau_1$ and $\tau_2$, respectively.
Since
$$
0\leq X_t^{C_1}-X_t^{C_2}
=\int_0^t(C_{2,s}-C_{1,s})\,ds
\leq(c_2-c_1)t,
$$
we have $\tau_2\leq\tau_1$ and, on the event $A=\{\tau_2<\infty\}$, $0\leq X_{\tau_2}^{C_1}\leq(c_2-c_1)\tau_2$.

Since $C_{1,t}\leq C_{2,t}$, we obtain
$$
\begin{aligned}
V^S(x,z,c_1)-V^S(x,z,c_2)
&\leq J(x,z;C_1)-J(x,z;C_2)+\varepsilon\\
&\leq\E_{x,z}\left[\int_{\tau_2}^{\tau_1}e^{-R_t}C_{1,t}\,dt;A\right]+\varepsilon\\
&\leq\E_{x,z}\left[e^{-R_{\tau_2}}V^S(X_{\tau_2}^{C_1},Z_{\tau_2},C_{1,\tau_2});A\right]+\varepsilon\\
&\leq L^x(c_2-c_1)\E_{x,z}\left[\tau_2e^{-\lr\tau_2};A\right]+\varepsilon\\
&\leq\frac{L^x}{e\,\lr}(c_2-c_1)+\varepsilon,
\end{aligned}
$$
where the third inequality follows from the strong Markov property of the uncontrolled process and the admissibility of the shifted control, the fourth from Lemma~\ref{lem:V.Lipschitz.in.x} and $R_{\tau_2}\geq\lr\tau_2$.
The last inequality follows from $te^{-\lr t}\leq1/(e\,\lr)$ for all $t\geq0$.
Letting $\varepsilon\downarrow0$ proves the result with $L:=L^x/(e\,\lr)$.
\end{proof}
Combining the previous three lemmas,
we are ready to prove Proposition~\ref{prop.glob.lipschitz}.

\begin{proof}[Proof of Proposition~\ref{prop.glob.lipschitz}]\label{proof.glob.lipschitz}
By Proposition~\ref{Monotone Optimal Value Function}, we have
\begin{align*}
0\le V^S(x_2,z,c_1)-V^S(x_1,z,c_2)
&=  V^S(x_2,z,c_1)-V^S(x_1,z,c_1) + V^S(x_1,z,c_1)-V^S(x_1,z,c_2) \\
&\le L^x (x_2-x_1) +  L^c (c_2-c_1),
\end{align*}
where for the bound in $(x_2-x_1)$ we used Lemmas~\ref{lem:upperbound.by.max.V.x} and~\ref{lem:V.Lipschitz.in.x} and for the bound in $(c_2-c_1)$ we used Lemma~\ref{lem:upperbound.by.max.V.c}.
The result follows by setting $L:=\max\{L^x,L^c\}$.
\end{proof}

\section{Proofs of viscosity results for  dividend rates in an interval}
\label{app:viscosity.Markov}

Throughout this appendix, $S=[\lc,\uc]$ and
$V_i(x,c)=V^S(x,i,c)$. We use the dynamic programming principle in
Lemma~\ref{DPP} and the continuity established in
Proposition~\ref{prop.glob.lipschitz}. The proofs extend the arguments
in \citet{AAM22} to account for regime switching.

\begin{proof}[Proof of Proposition~\ref{prop.value.viscosity.continuous.Markov}]
\label{proof:value.viscosity.Markov}

Fix $i\in E$, $x_0>0$, and $\lc\leq c_0<\uc$.
With initial regime $Z_0=i$, let
\[
J_1=\inf\{t>0:Z_t\neq i\}.
\]
For a vector-valued function
$\vec u=(u_j)_{j\in E}$ defined on
$[0,\infty)\times[\lc,\uc]$ and a scalar
$(2,1)$-differentiable function $f$, define
\[
\mathcal B_i[\vec u,f](y,d)
:=
\frac{\sigma_i^2}{2}f_{xx}(y,d)
+(\mu_i-d)f_x(y,d)
-(r_i+q_i)f(y,d)
+\sum_{j\neq i}q_{ij}u_j(y,d)
+d.
\]
Whenever $f(x_0,c_0)=V_i(x_0,c_0)$, we have
\[
\mathcal H_i[\vec V,f](x_0,c_0)
=
\max\left\{
\mathcal B_i[\vec V,f](x_0,c_0),
f_c(x_0,c_0)
\right\}.
\]

For $j\neq i$, let $N_{ij}$ count transitions from $i$ to $j$,
and define
\[
\widetilde N_{ij}(t)
:=
N_{ij}(t)
-q_{ij}\int_0^t \ind\{Z_{s-}=i\}\,ds.
\]
For the function $f$, an admissible control $C$, and a bounded
stopping time $\vartheta\leq J_1$, the martingale terms used below are
\begin{align*}
\mathcal M_{\vartheta}^{W,i}[f,C]
&:=
\sigma_i
\int_0^\vartheta
e^{-r_i s}
f_x(X_s^C,C_{s-})\,dW_s,\\
\mathcal M_{\vartheta}^{Z,i}[f,C]
&:=
\sum_{j\neq i}
\int_{(0,\vartheta]}
e^{-r_i s}
\bigl[
V_j(X_s^C,C_{s-})
-f(X_s^C,C_{s-})
\bigr]
\,d\widetilde N_{ij}(s).
\end{align*}
In the applications below, their integrands are bounded,
so both terms have zero expectation.

\emph{Supersolution property.}
Let $\varphi$ touch $V_i$ from below at $(x_0,c_0)$.
Monotonicity of $V_i$ gives
\[
\varphi_c(x_0,c_0)\leq0.
\]
Choose $0<\delta<x_0$ such that
\[
\varphi(y,c_0)\leq V_i(y,c_0)
\qquad
\text{for } |y-x_0|\leq\delta,
\]
and, under the constant strategy $C\equiv c_0$, define
\[
\eta
=
\inf\{t\geq0:|X_t^{c_0}-x_0|\geq\delta\},
\qquad
\theta_h
=
h\wedge\eta\wedge J_1.
\]
The dynamic programming principle, It\^o's formula, and compensation of the first regime jump,
using the actual continuation value at $J_1$, give, after taking expectations,
\[
0
\geq
\E_{x_0,i}
\left[
\int_0^{\theta_h}
e^{-r_i s}
\mathcal B_i[\vec V,\varphi](X_s^{c_0},c_0)
\,ds
\right].
\]
Since $\eta\wedge J_1>0$ almost surely, dividing by $h$
and applying bounded convergence yields
\[
\mathcal B_i[\vec V,\varphi](x_0,c_0)\leq0.
\]
Together with $\varphi_c(x_0,c_0)\leq0$, this proves
the supersolution property.

\emph{Subsolution property.}
Suppose, to the contrary, that a test function $\psi$
touches $V_i$ from above at $(x_0,c_0)$ and satisfies
\[
\mathcal H_i[\vec V,\psi](x_0,c_0)<0.
\]
Choose $\kappa>0$ and
\[
0<\delta<\min\{x_0,\uc-c_0\}
\]
such that, on
\[
K
=
[x_0-\delta,x_0+\delta]
\times
[c_0,c_0+\delta],
\]
we have
\[
V_i\leq\psi,
\qquad
\max\left\{
\mathcal B_i[\vec V,\psi],
\psi_c
\right\}
\leq-\kappa.
\]

For any $C\in\Pi_{c_0}^S$, put
\[
C_{0-}
=
\widehat C_{0-}
=
c_0,
\qquad
\widehat C
=
C\wedge(c_0+\delta),
\]
and define
\[
\theta
=
h\wedge J_1
\wedge
\inf\left\{
t\geq0:
|X_t^C-x_0|\geq\delta
\text{ or }
C_t\geq c_0+\delta
\right\}.
\]
The stopping time $\theta$ may be zero because of an initial rate increase.
By monotonicity in the rate and the local contact inequality,
\[
V_{Z_\theta}(X_\theta^C,C_\theta)
\leq
\begin{cases}
\psi(X_\theta^C,\widehat C_\theta),
& \theta<J_1,\\[1mm]
V_{Z_{J_1}}(X_\theta^C,C_{\theta-}),
& \theta=J_1.
\end{cases}
\]
In the second case, the value at the inherited rate already allows
an immediate increase after the regime switch.

Let $\widehat C^{\mathrm{co}}$ denote the continuous part of
$\widehat C$, starting from zero, and set
\[
K_\theta^C
:=
\int_0^\theta
e^{-r_i s}
\,d\widehat C_s^{\mathrm{co}}
+
\sum_{\substack{0\leq s\leq\theta\\ s<J_1}}
e^{-r_i s}
\Delta\widehat C_s.
\]
The sum includes the initial jump
\[
\Delta\widehat C_0
=
\widehat C_0-c_0,
\]
but excludes a possible control jump at $J_1$.
Every included jump satisfies
\[
\psi(X_s^C,\widehat C_s)
-
\psi(X_s^C,\widehat C_{s-})
\leq
-\kappa
\Delta\widehat C_s,
\]
and the continuous control term has the same bound.

Applying It\^o's formula up to $\theta$, compensating the regime jump,
and using the terminal bounds above gives
\begin{align*}
&\E_{x_0,i}
\left[
\int_0^\theta
e^{-R_s}C_s\,ds
+
e^{-R_\theta}
V_{Z_\theta}(X_\theta^C,C_\theta)
\right]
\\
&\qquad\leq
\psi(x_0,c_0)
-
\kappa
\E_{x_0,i}
\left[
\int_0^\theta
e^{-r_i s}\,ds
+
K_\theta^C
\right].
\end{align*}
The martingale terms are
\[
\mathcal M_\theta^{W,i}[\psi,C]
\qquad\text{and}\qquad
\mathcal M_\theta^{Z,i}[\psi,C],
\]
with zero expectation.
Their integrands use
\[
C_{s-}
=
\widehat C_{s-},
\qquad
0<s\leq\theta,
\]
and the regime jump is included at $\theta=J_1$ using
the inherited rate.

Let
\[
\zeta_i
=
\max_{\lc\leq d\leq\uc}
|\mu_i-d|
\]
and choose $h>0$ such that
\[
\zeta_i h<\delta/2.
\]
By independence of $W$ and $Z$, the event
\[
A_h
=
\left\{
J_1>h,\quad
\sup_{0\leq s\leq h}
|\sigma_iW_s|
<
\delta/2
\right\}
\]
has positive probability.
On $A_h$, the surplus remains in
\[
(x_0-\delta,x_0+\delta)
\]
up to the stopping time $\theta$, for every admissible control.
Hence, either $\theta=h$, or $\theta<h$ and
\[
\widehat C_\theta-c_0=\delta.
\]
Consequently,
\[
\E_{x_0,i}
\left[
\int_0^\theta
e^{-r_i s}\,ds
+
K_\theta^C
\right]
\geq
\P_i(A_h)
e^{-r_i h}
\min\{h,\delta\}
=:m>0,
\]
where $m$ is independent of $C$.

For each fixed control, conditioning at $\theta(C)<\tau$
bounds its expected remaining payoff by the value function
at the state reached at $\theta$. Hence
\[
J(x_0,i;C)
\leq
\psi(x_0,c_0)-\kappa m.
\]
Taking the supremum over $C$ contradicts
\[
V_i(x_0,c_0)
=
\psi(x_0,c_0).
\]

If $c_0=\lc$, the same arguments apply with the touching conditions
understood relative to the admissible domain
\[
(0,\infty)\times[\lc,\uc].
\]
At $c=\uc$, the equation is the constant-rate system,
and the boundary conditions follow from
Proposition~\ref{prop:optimized.boundary.values}.
\end{proof}

\begin{proof}[Proof of Lemma~\ref{lem.comparison.continuous.Markov}]
\label{proof:comparison.Markov}
We adapt the comparison argument of \citet{AAM22}.
For $\varepsilon,\eta>0$, set
\[
h(c)=1+\uc-c,\qquad
\vec w^\varepsilon
=
\vec w+\varepsilon h(c)\vec1,
\qquad
\vec v^\eta
=
\vec v-\frac{\eta}{c-\lc}\vec1,
\quad c>\lc.
\]
Since $\mQ\vec1=\vec0$, the perturbation
$\varepsilon h(c)\vec1$ affects only the discount term
and the derivative with respect to the dividend rate.
Indeed, let $\phi$ be a lower test function for
$w_i^\varepsilon$ at $(x,c)$ and set
\[
\widetilde\phi(y,d)
=
\phi(y,d)-\varepsilon h(d).
\]
Then $\widetilde\phi$ is a lower test function for $w_i$
at $(x,c)$. Since $\vec w$ is a viscosity supersolution,
we have
\[
\mathcal H_i[\vec w,\widetilde\phi](x,c)\leq0.
\]
Moreover,
\[
\mathcal B_i[\vec w^\varepsilon,\phi](x,c)
=
\mathcal B_i[\vec w,\widetilde\phi](x,c)
-\varepsilon r_i h(c),
\]
because $\mQ\vec1=\vec0$, while
\[
\phi_c(x,c)
=
\widetilde\phi_c(x,c)-\varepsilon,
\]
since $h'(c)=-1$. Hence
\[
\mathcal B_i[\vec w^\varepsilon,\phi](x,c)
\leq
-\varepsilon r_i h(c),
\qquad
\phi_c(x,c)\leq-\varepsilon.
\]
Similarly, let $\psi$ be an upper test function for
$v_i^\eta$ at $(x,c)$, with $c>\lc$, and define
\[
\widetilde\psi(y,d)
=
\psi(y,d)+\frac{\eta}{d-\lc}.
\]
Then $\widetilde\psi$ is an upper test function for $v_i$
at $(x,c)$. Since $\vec v$ is a viscosity subsolution,
\[
\mathcal H_i[\vec v,\widetilde\psi](x,c)\geq0.
\]
Moreover,
\[
\mathcal B_i[\vec v^\eta,\psi](x,c)
=
\mathcal B_i[\vec v,\widetilde\psi](x,c)
+
\frac{r_i\eta}{c-\lc},
\]
and
\[
\psi_c(x,c)
=
\widetilde\psi_c(x,c)
+
\frac{\eta}{(c-\lc)^2}.
\]
Hence $\vec v^\eta$ is also a viscosity subsolution
on $(0,\infty)\times(\lc,\uc)$.

Fix $\varepsilon,\eta>0$ and assume that
$\vec v^\eta-\vec w^\varepsilon$ is positive somewhere.
Using the boundary inequalities, the uniform behavior at infinity,
and the fact that
\[
\vec v^\eta(x,c)\to-\infty
\qquad\text{as }c\downarrow\lc,
\]
we may choose
\[
\mathcal K=[0,R]\times[a,\uc],
\qquad a>\lc,
\]
such that
\[
m_*:=
\max_{i\in E,\,\xi\in\mathcal K}
\bigl(v_i^\eta(\xi)-w_i^\varepsilon(\xi)\bigr)>0
\]
and
\[
v_i^\eta-w_i^\varepsilon\leq-\kappa
\quad\text{on }\partial\mathcal K
\]
for some $\kappa>0$ and every $i$.

Maximize over $i\in E$ and $(x,c),(y,d)\in\mathcal K$
the function
\[
\Phi_\alpha(i,x,c,y,d)
=
v_i^\eta(x,c)-w_i^\varepsilon(y,d)
-\frac{\alpha}{2}
\bigl((x-y)^2+(c-d)^2\bigr),
\]
and denote a maximizer by
\[
(i_\alpha,x_\alpha,c_\alpha,y_\alpha,d_\alpha).
\]
Let $L_*$ be a common Lipschitz constant on $\mathcal K$
for the perturbed functions. Comparing with a diagonal
point gives
\[
\left\|
(x_\alpha,c_\alpha)-(y_\alpha,d_\alpha)
\right\|
\leq
\frac{2L_*}{\alpha}.
\]
If either maximizing point were on $\partial\mathcal K$,
then
\[
\Phi_\alpha
\leq
-\kappa+\frac{L_*^2}{2\alpha}
<0
\]
for large $\alpha$, whereas its maximum is at least $m_*$.
Thus both points are interior for sufficiently large
$\alpha$.

Put $i=i_\alpha$ and, for $j\in E$, define
\[
\Delta_{j,\alpha}
=
v_j^\eta(x_\alpha,c_\alpha)
-
w_j^\varepsilon(y_\alpha,d_\alpha).
\]
Then
\[
\Delta_{i,\alpha}\geq m_*.
\]
Applying Theorem~3.2 of \citet{CrandallIshiiLions92},
the test derivatives with respect to the dividend rate
in the two viscosity inequalities coincide and equal
\[
\alpha(c_\alpha-d_\alpha).
\]
By the strict supersolution property,
\[
\alpha(c_\alpha-d_\alpha)
\leq
-\varepsilon
<0.
\]
Since the common rate derivative is strictly negative,
the subsolution inequality for $\vec v^\eta$ at
$(x_\alpha,c_\alpha)$ implies that the first term
in the maximum in \eqref{Hamiltonian.continuous.Markov}
is nonnegative, with the zero-order terms evaluated
at $\vec v^\eta(x_\alpha,c_\alpha)$ and the spatial
derivatives given by the corresponding limiting upper
test derivatives.

Similarly, let $Y_\alpha$ denote the second-order coefficient
in the surplus variable supplied by Theorem~3.2 of
\citet{CrandallIshiiLions92} for $w_i^\varepsilon$ at
$(y_\alpha,d_\alpha)$.
The strict supersolution inequality yields
\[
\frac{\sigma_i^2}{2}Y_\alpha
+(\mu_i-d_\alpha)\alpha(x_\alpha-y_\alpha)
-(r_i+q_i)w_i^\varepsilon(y_\alpha,d_\alpha)
+\sum_{j\neq i}q_{ij}
w_j^\varepsilon(y_\alpha,d_\alpha)
+d_\alpha
\leq
-\varepsilon r_i h(d_\alpha).
\]
Subtracting these inequalities and discarding the
nonpositive diffusion contribution gives
\[
\varepsilon r_i h(d_\alpha)
\leq
(c_\alpha-d_\alpha)
\bigl[1-\alpha(x_\alpha-y_\alpha)\bigr]
+\sum_{j\in E}q_{ij}\Delta_{j,\alpha}
-r_i\Delta_{i,\alpha}.
\]
Since the maximum is also taken over the regimes,
\[
\Delta_{j,\alpha}
\leq
\Delta_{i,\alpha}
\qquad
\text{for every }j\in E,
\]
and hence
\[
\sum_{j\in E}q_{ij}\Delta_{j,\alpha}
=
\sum_{j\neq i}q_{ij}
\bigl(
\Delta_{j,\alpha}-\Delta_{i,\alpha}
\bigr)
\leq0.
\]
Keeping $\varepsilon,\eta,R,a$ fixed, the constants
$m_*>0$ and $L_*$ are independent of $\alpha$.
Consequently,
\[
0<\lr m_*
\leq
|c_\alpha-d_\alpha|
\bigl(
1+\alpha|x_\alpha-y_\alpha|
\bigr)
\leq
\frac{2L_*(1+2L_*)}{\alpha}
\longrightarrow0
\qquad
\text{as }\alpha\to\infty.
\]
This is a contradiction, since the fixed positive number
$\lr m_*$ cannot be bounded above by a quantity tending
to zero. Therefore,
\[
\vec v^\eta
\leq
\vec w^\varepsilon
\qquad
\text{for every }
\varepsilon,\eta>0
\text{ and }c>\lc.
\]
For each fixed $x\geq0$ and $c\in(\lc,\uc]$, letting
$\eta\downarrow0$ with $\varepsilon>0$ fixed gives
\[
\vec v(x,c)
\leq
\vec w^\varepsilon(x,c)
=
\vec w(x,c)
+\varepsilon h(c)\vec1.
\]
Letting $\varepsilon\downarrow0$ then yields
\[
\vec v(x,c)
\leq
\vec w(x,c),
\qquad
c>\lc.
\]
Finally, for each fixed $x\geq0$, letting
$c\downarrow\lc$ and using the continuity of
$\vec v$ and $\vec w$ extends the inequality to
$c=\lc$.
\end{proof}

\section{Proofs for finite dividend rates}
\label{app:finite.rates}

\begin{proof}[Proof of Proposition~\ref{prop:finite.recursion.stopping}]
For $C\in\Pi_{c_0}^{S\cup\{c_0\}}$, let $\theta$ be the first time its rate enters $S$.
Until $\theta$, the strategy pays $c_0$, so the surplus up to that time is $X^{c_0}$.
On $\{\theta<\tau^{c_0}\}$, the conditional payoff from $\theta$ onward is bounded above by $V_{Z_\theta}^{\,1}(X_\theta^{c_0})$ by the strong Markov property.
Taking the supremum over admissible strategies gives the upper bound in~\eqref{eq:finite.recursion.stopping}.

Conversely, fix a stopping time $\theta$ and consider the admissible strategy paying $c_0$ before $\theta$ and $c_1$ from $\theta$ onward.
Applying the dynamic programming principle of Lemma~\ref{DPP} at $\theta$, we obtain
$$
V_i^{\,0}(x)\geq\E_{x,i}\left[
\int_0^{\theta\wedge\tau^{c_0}}e^{-R_t}c_0\,dt
+\ind_{\{\theta<\tau^{c_0}\}}e^{-R_\theta}V_{Z_\theta}^{\,1}(X_\theta^{c_0})
\right].
$$
Taking the supremum over $\theta$ gives the reverse inequality in~\eqref{eq:finite.recursion.stopping}.
Fix $i\in E$, set $\beta_i=r_i+q_i$, and write $Y_t^i=x+(\mu_i-c_0)t+\sigma_iW_t$ for the surplus before the first regime transition, with ruin time $\tau_0^i=\inf\{t\geq0:Y_t^i=0\}$.
Conditioning on the first regime transition gives
\begin{equation}\label{eq:finite.recursion.scalar}
V_i^{\,0}(x)=\sup_{\theta}\E_x\left[
\int_0^{\theta\wedge\tau_0^i}e^{-\beta_it}
\left(c_0+\sum_{j\ne i}q_{ij}V_j^{\,0}(Y_t^i)\right)\,dt
+\ind_{\{\theta<\tau_0^i\}}e^{-\beta_i\theta}V_i^{\,1}(Y_\theta^i)
\right],
\end{equation}
where $\theta$ now ranges over stopping times of $Y^i$.
The transition time is independent of $Y^i$, which adds the transition rate $q_i$ to the discount rate.
A transition to $j$ gives the continuation value~$V_j^{\,0}$, including the option to stop immediately in the new regime.

Let $I=(a,b)$ with $0<a<b<\infty$, and let $\eta$ be the first exit time of $Y^i$ from $I$.
Waiting until $\eta$ gives
\begin{equation}\label{eq:finite.recursion.scalar.supermean}
V_i^{\,0}(x)\geq\E_x\left[
e^{-\beta_i\eta}V_i^{\,0}(Y_\eta^i)
+\int_0^\eta e^{-\beta_it}
\left(c_0+\sum_{j\ne i}q_{ij}V_j^{\,0}(Y_t^i)\right)\,dt
\right],\qquad x\in I.
\end{equation}
The optimal stopping envelope gives equality when $\overline I\subset\cC_i^0$.
Since the running reward is continuous and $\sigma_i>0$, the Feynman--Kac formula then gives $V_i^{\,0}\in C^2(\cC_i^0)$ and
\begin{equation}\label{eq:finite.recursion.scalar.ODE}
\frac{\sigma_i^2}{2}(V_i^{\,0})''+(\mu_i-c_0)(V_i^{\,0})'-\beta_i V_i^{\,0}
+c_0+\sum_{j\ne i}q_{ij}V_j^{\,0}=0
\qquad\text{on }\cC_i^0.
\end{equation}

For $0<h<x$, let $\eta_h$ be the exit time from $(x-h,x+h)$ and put $p_\pm(h)=\E_x[e^{-\beta_i\eta_h};\,Y_{\eta_h}^i=x\pm h]$.
The exit probabilities are $1/2+O(h)$ and $\E_x[\eta_h]=O(h^2)$, so $p_\pm(h)=1/2+O(h)$ and $1-p_-(h)-p_+(h)=O(h^2)$.
Applying~\eqref{eq:finite.recursion.scalar.supermean} to $(x-h,x+h)$ and dropping the nonnegative integral gives $V_i^{\,0}(x)\geq p_-(h)V_i^{\,0}(x-h)+p_+(h)V_i^{\,0}(x+h)$.
Since $V_i^{\,0}$ is bounded and Lipschitz, for $x-h,x+h\in I$ and sufficiently small $h$ there is a constant $C_I$ such that
$$
V_i^{\,0}(x+h)+V_i^{\,0}(x-h)-2V_i^{\,0}(x)\leq C_Ih^2.
$$
Thus $V_i^{\,0}$ is locally semi-concave, with $(V_i^{\,0})'(s+)\leq (V_i^{\,0})'(s-)$, see \citet[Theorems 2.1.10 and 3.3.6]{Cannarsa2004}.
At a contact point $s\in\cD_i^0$, the function $V_i^{\,0}-V_i^{\,1}$ has a minimum, so
$$
(V_i^{\,0})'(s-)\leq (V_i^{\,1})'(s)\leq (V_i^{\,0})'(s+)\leq (V_i^{\,0})'(s-).
$$
This proves~\eqref{eq:finite.recursion.smooth.fit}.
Together with $V_i^{\,0}\in C^2(\cC_i^0)$, it gives differentiability throughout $(0,\infty)$, and local semi-concavity gives continuity of the derivative.

Finally, suppose that $(V_i^{\,1})'$ is locally Lipschitz.
On $I\cap\cC_i^0$, Equation~\eqref{eq:finite.recursion.scalar.ODE} bounds $(V_i^{\,0})''$.
For $x<y$ in $I$, use this bound directly if $[x,y]\subset\cC_i^0$.
Otherwise, use it before the first and after the last contact point in $[x,y]$, and use smooth fit and the Lipschitz bound for $(V_i^{\,1})'$ between those two points.
Hence $(V_i^{\,0})'$ is Lipschitz on $I$, and since $I$ was arbitrary, $(V_i^{\,0})'$ is locally Lipschitz on $(0,\infty)$.

Finally, let $\phi\in C^2$ touch $V_i^{\,0}$ from below at $x>0$.
Applying~\eqref{eq:finite.recursion.scalar.supermean} to a sufficiently small interval around $x$, replacing the terminal value by $\phi$ and using It\^o's formula, we obtain, by shrinking the interval to $x$,
$$
\frac{\sigma_i^2}{2}\phi''(x)+(\mu_i-c_0)\phi'(x)-\beta_i V_i^{\,0}(x)
+c_0+\sum_{j\ne i}q_{ij}V_j^{\,0}(x)\leq0.
$$
Since $V_i^{\,0}\geq V_i^{\,1}$, this gives the viscosity supersolution property.
The viscosity subsolution property follows from~\eqref{eq:finite.recursion.scalar.ODE} on $\cC_i^0$ and from $V_i^{\,0}=V_i^{\,1}$ on $\cD_i^0$.
If $(V_i^{\,1})'$ is locally Lipschitz, the maximum equation also holds almost everywhere, by the local Lipschitz continuity of $(V_i^{\,0})'$.
\end{proof}

\begin{proof}[Proof of Theorem~\ref{thm:finite.recursion.verification}]
By continuity, \eqref{eq:finite.recursion.verify} gives $u_i\geq V_i^{\,1}$ everywhere.
The differential term is nonpositive almost everywhere and vanishes almost everywhere on $\{u_i>V_i^{\,1}\}$.

Set
$$
M_t=e^{-R_{t\wedge\tau^{c_0}}}u_{Z_{t\wedge\tau^{c_0}}}(X_{t\wedge\tau^{c_0}}^{c_0})
+\int_0^{t\wedge\tau^{c_0}}e^{-R_s}c_0\,ds.
$$
For sufficiently large $n$, let $\eta_n=\inf\{t\geq0:X_t^{c_0}\notin(1/n,n)\}\wedge n$.
Applying the generalized It\^o formula, with the regime-jump compensator, up to $\eta_n$, we obtain that $M_{t\wedge\eta_n}$ is a supermartingale and $M_{t\wedge\eta_n\wedge\theta^*}$ is a martingale.
Indeed, by the occupation-time formula and $\sigma_i>0$, the exceptional spatial null sets contribute no drift, and the differential term is nonpositive everywhere outside these null sets and vanishes in the continuation region.
Since $\eta_n\uparrow\tau^{c_0}$ almost surely and $|M_t|\leq\sup_{i\in E}\|u_i\|_\infty+c_0/\lr$, dominated convergence allows us to remove localization.
Consequently, $M_t$ is a supermartingale and $M_{t\wedge\theta^*}$ is a martingale.
The same bound, together with $R_t\geq\lr t$, allows us to pass to the limit at infinite stopping times.

Optional sampling at $\theta\wedge\tau^{c_0}$, together with $\vec u\geq\vec V^{\,1}$ and $\vec u(0)=\vec0$, shows that $u_i(x)$ dominates the payoff in~\eqref{eq:finite.recursion.stopping} for every $\theta$.
For $\theta=\theta^*$, equality holds because the drift vanishes before stopping and $u_{Z_{\theta^*}}(X_{\theta^*}^{c_0})=V_{Z_{\theta^*}}^{\,1}(X_{\theta^*}^{c_0})$ on $\{\theta^*<\tau^{c_0}\}$.
Thus $\theta^*$ attains the stopping value and $\vec u=\vec V^{\,0}$.
The assertions about continuation follow by concatenation as in Proposition~\ref{prop:finite.recursion.stopping}.
\end{proof}

\section{Proofs for the switching-band results}
\label{app:large-surplus}

\begin{proof}[Proof of Lemma~\ref{lem:uniform.large.surplus}]
\label{proof:uniform.large.surplus}
The assertion is immediate if $\uc=0$.
Otherwise set $G_i=V_i^{\uc}$.
The fixed-rate representation~\eqref{eq:fixed.rate.representation} gives
$$
\vec G(x)=\uc\bigl(\vec\rho-e^{\Lambda^-x}\vec\rho\bigr),
$$
where $\Lambda^-$ is evaluated at rate $\uc$.
Consequently, the derivatives $G_i'$ are bounded and converge to zero as $x\to\infty$.
Choose $R>0$ with $G_i'(x)\leq 1/2$ for $x\geq R$, and $L\geq1$ such that $G_i'(x)\leq L$ for all $x\geq0$ and $i\in E$.
For $t\geq0$ put
$$
P_i(t)=3\sigma_i^2t-3(\mu_i-\uc)t^2-r_it^3.
$$
Since $r_i>0$ and $E$ is finite, the $P_i$ are bounded above and tend uniformly to $-\infty$ as $t\to\infty$.
Choose $\varepsilon>0$ such that $\varepsilon P_i(t)\leq1/4$ for all $i,t$, and then choose $x_0>R$ such that
$$
L-1+\varepsilon P_i(t)\leq0,
\qquad t\geq x_0-R,\quad i\in E.
$$
Define $h(x)=\varepsilon(x_0-x)_+^3$ and
$$
U_i(x,c)=G_i(x)+(\uc-c)h(x),\qquad 0\leq c\leq\uc.
$$
The function $U$ is bounded, nonnegative, $C^2$ in $x$, nonincreasing in $c$, and equal to $G$ for $x\geq x_0$.
Since $\mQ\vec1=\vec0$ and $\vec G$ solves the fixed-rate equation at $\uc$, for $0<x<x_0$ and $t=x_0-x$ one has
\begin{equation}\label{eq:ber.tail.residual}
\begin{aligned}
&\bigl[\cL^{\{c\}}\vec U(\cdot,c)-\mR\vec U(\cdot,c)+c\vec1\bigr]_i(x)\\
&\quad=(\uc-c)\bigl[G_i'(x)-1+\varepsilon P_i(t)-3\varepsilon(\uc-c)t^2\bigr].
\end{aligned}
\end{equation}
For $R\leq x<x_0$ the bracket is at most $-1/4$; for $0<x<R$ it is nonpositive by the choice of $x_0$.
For $x\geq x_0$, the residual is $(\uc-c)(G_i'(x)-1)\leq0$.
Thus
\begin{equation}\label{eq:bands.tail.direct.supersolution}
\cL^{\{c\}}\vec U(\cdot,c)-\mR\vec U(\cdot,c)+c\vec1\leq\vec0,
\qquad x>0,\quad 0\leq c\leq\uc.
\end{equation}

Let $C\in\Pi_c^S$ and let $\tau$ be its ruin time.
Applying the regime-switching It\^o formula to $G_{Z_t}(X_t^C)$ and integration by parts to $(\uc-C_t)h(X_t^C)$, with discounting and stopping at $t\wedge\tau$, gives
$$
\begin{aligned}
&\E_{x,i}\left[e^{-R_{t\wedge\tau}}U_{Z_{t\wedge\tau}}(X_{t\wedge\tau}^C,C_{t\wedge\tau})
+\int_0^{t\wedge\tau}e^{-R_s}C_s\,ds\right]\\
&=\E_{x,i}[U_i(x,C_0)]\\
&\quad+\E_{x,i}\left[\int_0^{t\wedge\tau}e^{-R_s}
\bigl[\cL^{\{C_s\}}\vec U(\cdot,C_s)-\mR\vec U(\cdot,C_s)+C_s\vec1\bigr]_{Z_s}(X_s^C)\,ds\right]\\
&\quad-\E_{x,i}\left[\int_{(0,t\wedge\tau]}e^{-R_s}h(X_s^C)\,dC_s\right]\\
&\leq U_i(x,c).
\end{aligned}
$$
The martingale terms have zero expectation since $G_i$, $G_i'$ and $h'$ are bounded.
The inequality follows from~\eqref{eq:bands.tail.direct.supersolution}, the nonnegativity of $h$, the monotonicity of $C$ and $C_0\geq c$.
Since $U\geq0$, letting $t\to\infty$ and taking the supremum over $C\in\Pi_c^S$ gives $V^S(x,i,c)\leq U_i(x,c)$.
An immediate increase to $\uc$ gives the reverse bound $V^S(x,i,c)\geq G_i(x)$.
For $x\geq x_0$, $U_i(x,c)=G_i(x)$, proving the result.
\end{proof}

\bibliographystyle{apalike}
\bibliography{references}

\end{document}